\documentclass[aps,prx,reprint,amsmath,amssymb,longbibliography]{revtex4-2}

\usepackage[bookmarks=false,linkcolor=NavyBlue,urlcolor=NavyBlue,colorlinks,citecolor=NavyBlue]{hyperref}
\usepackage{graphicx}
\usepackage{amsmath}
\usepackage{bm}
\usepackage[svgnames]{xcolor}
\usepackage{enumerate}
\usepackage[normalem]{ulem}
\usepackage{orcidlink}
\usepackage{microtype}
\usepackage{comment}

\graphicspath{{./figures/}}

\newcommand{\figref}[2]{\hyperref[#1]{\ref{#1}(#2)}}
\newcommand{\figsref}[2]{\hyperref[#1]{\ref{#1}#2}}

\makeatletter
\let\rtx@l@subsection\l@subsection
\let\rtx@l@subsubsection\l@subsubsection
\def\l@subsection{\ifnum\c@tocdepth<2 \expandafter\@gobbletwo\else\expandafter\rtx@l@subsection\fi}
\def\l@subsubsection{\ifnum\c@tocdepth<3 \expandafter\@gobbletwo\else\expandafter\rtx@l@subsubsection\fi}
\makeatother

\begin{document}

\newcommand{\Cornell}{Department of Physics, Cornell University, Ithaca, NY 14853, USA}

\author{Omri Lesser\,\orcidlink{0000-0002-8616-6284}}
\affiliation{\Cornell}

\author{Asadullah Bhuiyan\,\orcidlink{0000-0001-5851-3771}}
\affiliation{\Cornell}

\author{Debanjan Chowdhury\,\orcidlink{0000-0003-0758-0282}}
\affiliation{\Cornell}

\title{Hysteretic dynamics of nonlinear learning in neural networks}

\begin{abstract}
Neural networks with nonlinear activation functions can approximate any continuous function to arbitrary accuracy if made wide enough. But what happens if the activation function is perturbatively close to being linear? Through numerical experiments and theoretical analysis, we investigate learning in such a setting, where the nonlinearity of the activation is controlled by a small parameter $p$. We find that nonlinear features are learned parametrically slower in $p$ than linear ones, leading to a threshold phenomenon: for a fixed training time, the loss remains close to its linear baseline until $p$ crosses a finite value $p_{*}$. We demonstrate this across different tasks and activation functions, and derive an effective description for the origin of the different rates in solvable limits. We also observe hysteresis during up and down sweeps of $p$; the networks end up in different states after the respective sweeps. We show that this coexistence is not controlled by multiple minima in the loss function. Our results provide a controlled handle on the theory of learning around a solvable limit, and pave the way for further analysis of learning and memory effects in neural networks. 
\end{abstract}
\maketitle

\setcounter{tocdepth}{1}
\tableofcontents

%%%%%%%%%%%%%%%%%%%%%%%%%%%%%%%%%%%%%%%%%%%%%%%%%%%%%%%%%%%
%%%%%%%%%%%%%%%%%%%%%%%%%%%%%%%%%%%%%%%%%%%%%%%%%%%%%%%%%%%
%%%%%%%%%%%%%%%%%%%%%%%%%%%%%%%%%%%%%%%%%%%%%%%%%%%%%%%%%%%

\begin{figure*}
    \centering
    \includegraphics[width=\textwidth]{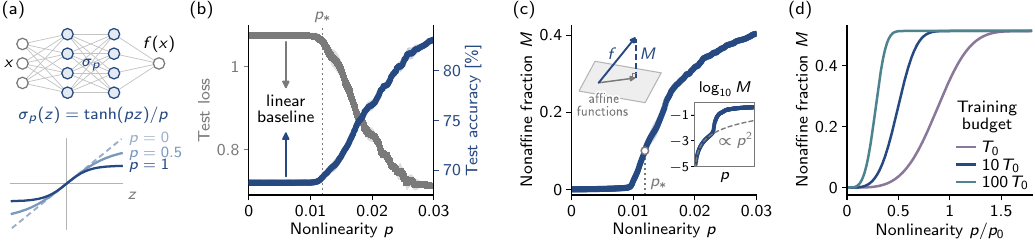}
    \caption{
    (a)~Multilayer perceptron (MLP) with an activation function $\sigma_{p}(z)$ whose nonlinearity is tuned continuously by a small parameter, $p$; we use the example, $\sigma_{p}(z) = \tanh(pz)/p$.
    (b)~Test loss (gray) and accuracy (blue) for an MLP trained on the KMNIST character-classification task, for different values of the nonlinearity $p$. There is a finite threshold $p_{*}$ below which the network's performance is nearly identical to that of a simple linear fit. We define $p_*$ as the value of $p$ at which the nonaffine fraction $M$ in panel (c) first reaches 0.1 (open circle there).
    (c)~The nonaffine fraction $M$ captures the deviation of the trained function from the space of affine functions (left inset), with a clear threshold across $p_*$ as in panel (b); the right inset shows, on a logarithmic scale, the sharp growth near $p_{*}$ and the $\propto p^2$ behavior below $p_{*}$.
    (d)~The simplified analytical model captures the threshold behavior and its dependence on the training budget $T$. The curves follow Eq.~\eqref{eq:M_onset_simplified} for scaled tanh, with $A_k/A_1=0.6$ and the linear mode already learned. $T_0$ is a reference budget, and $p_0$ is the nonlinearity at which the nonlinear mode is learned within it, $\lambda_k(p_0)\,T_0=1$.
    The MLPs had two hidden layers of 128 neurons each, and were trained for 30 epochs using the Adam optimizer with learning rate $10^{-3}$.
    }
    \label{fig:onset}
\end{figure*}

\section{Introduction}
A fundamental result in the theory of neural networks (NNs) is the \emph{universal approximation theorem}, which states that sufficiently wide networks can approximate any continuous function to arbitrary accuracy~\cite{cybenko_approximation_1989,hornik_multilayer_1989,leshno_multilayer_1993,pinkus_approximation_1999,nielsen_neural_2015}.
This insight is at the heart of deep networks, giving mathematical foundations for their expressive power~\cite{lecun_deep_2015}.
With the rapid pace of progress made in the field in recent years, it is natural to explore the fundamental limitations of this result, e.g., the required network size~\cite{barron_universal_1993}, the role of depth~\cite{telgarsky_benefits_2016,eldan_power_2016}, and whether gradient-based training can actually find the approximating network~\cite{shalevshwartz_failures_2017}.

At its core, any NN is composed of a cascade of linear operations and nonlinear functions. 
For example, in a multilayer perceptron (MLP)~\cite{rumelhart_learning_1986}, each neuron is fed a linear combination of the outputs of the previous layer, and applies a nonlinear \emph{activation function}. 
Without the nonlinear activation, the network reduces to a linear object, which can only realize a very limited set of target (affine) functions~\cite{baldi_neural_1989,saxe_exact_2014}.
There are various practical considerations for choosing the activation function, with popular choices being the rectified linear unit (ReLU)~\cite{nair_rectified_2010,glorot_deep_2011} and tanh~\cite{lecun_efficient_1998}, as well as their variants~\cite{maas_rectifier_2013,he_delving_2015,hendrycks_gaussian_2016}. 
The universal approximation theorem is agnostic to the particular choice and holds for any non-polynomial activation function~\cite{leshno_multilayer_1993}.
The role of the activation function has been investigated in several contexts, including signal propagation in deep networks~\cite{poole_exponential_2016,pennington_resurrecting_2017,lesser_competing_2026}, the spectral properties of random features~\cite{pennington_nonlinear_2017,mei_generalization_2022}, and feature learning by gradient descent~\cite{benarous_online_2021,ba_high_2022}.
It is not known, however, how strongly nonlinear the activation must be for a trained network to perform complex tasks; specifically, whether infinitesimal nonlinearity is sufficient or a finite threshold is needed.
On the practical side, the question has direct implications, since the nonlinear operations are often the costly ones.

The limit of a weak nonlinearity is a natural starting point for theory.
Deep linear networks can be solved exactly~\cite{saxe_exact_2014}, and so can infinitely wide networks, which train like a fixed kernel~\cite{jacot_ntk_2018,lee_wide_2020}.
However, neither of them learns nonlinear features: the former can only realize affine functions, and the latter has no feature learning~\cite{chizat_lazy_2019}.
In principle, a nonlinearity parametrized by a small parameter enables an expansion about the linear network and provides a controlled setting for understanding how nonlinear features are learned.
For tanh-like activations, weakening the nonlinearity is also closely related to shrinking the initialization, and the associated scale is known to control the ability of the network to learn features~\cite{chizat_lazy_2019,woodworth_kernel_2020}.
Learning often proceeds through abrupt changes, as in saddle-to-saddle dynamics~\cite{jacot_saddle_2021,abbe_sgd_2023} and in grokking~\cite{power_grokking_2022}, which has been linked to a transition from lazy training to feature learning~\cite{kumar_grokking_2024}.
Such changes have been described as phase transitions~\cite{rubin_grokking_2024}; high-dimensional learning and inference problems indeed show sharp transitions in the limit of infinitely many variables~\cite{engel_statistical_2001,baik_phase_2005,benarous_algorithmic_2020,kim_landau_2026}.
A training run at a finite training budget (number of training epochs), however, is most faithfully described by taking the underlying \emph{dynamics} into account.
In a kinetic glass transition, for example, the frozen state depends on the cooling rate, and reheating produces hysteresis~\cite{patron_kinetic_2024}.
Telling a thermodynamic transition apart from a kinetic one requires a setting in which both the loss landscape and the training dynamics are under theoretical control.

In this manuscript, we investigate these questions systematically by introducing a small parameter $p$ that provides a tunable nonlinearity in the activation function.
In Sec.~\ref{sec:onset}, we observe in numerical experiments a threshold behavior as a function of $p$: for small $p$ the network is in the linear regime, and a finite threshold is required for the network to make use of its nonlinearity within a fixed training budget.
In Sec.~\ref{sec:onset-analytics}, we explain this threshold with analytically solvable simplified models, in the spirit of the statistical mechanics of learning~\cite{saad_online_1995,engel_statistical_2001,saxe_exact_2014,bahri_statistical_2020}.
The threshold is not indicative of any continuous phase transition as a function of $p$.
Instead, the existence of the threshold, as well as the sub-threshold behavior, traces to a strong rate effect; the nonlinear features are learned parametrically slower in $p$ than linear ones, which has parallels with the simplicity bias of gradient descent~\cite{kalimeris_sgd_2019,rahaman_spectral_2019,refinetti_neural_2023,benarous_online_2021}.
In Sec.~\ref{sec:hysteresis-phenomenology}, we observe hysteresis, namely different behavior of the training dynamics depending on whether $p$ is swept up versus down; the upsweep resembles continuation methods that gradually increase the nonlinearity during training~\cite{gulcehre_mollifying_2017,yang_homotopy_2025}.
In Sec.~\ref{sec:hysteresis-origin}, we show how hysteresis emerges from simple models of the training dynamics, in which the memory is carried by slowly trained weights rather than by the coexisting minima of the loss that would underlie a first-order phase transition.
We conclude in Sec.~\ref{sec:conclusion} with open questions, including the role of width and the extension to other architectures.

\section{Tunable nonlinearity and the onset}\label{sec:onset}
We let the activation function $\sigma_{p}(z)$ depend on a continuous parameter $p$ (here $z$ is the preactivation, fed from the previous layer), with $\sigma_{p=0}(z)=z$, i.e., the activation becomes the identity at $p=0$.
We also require that $\sigma_{p}(z)$ is continuous with respect to both $p$ and $z$.
The setup is demonstrated in Fig.~\figref{fig:onset}{a}. For the sake of concreteness, we focus on two examples.
The first (``scaled tanh'') is $\sigma_{p}(z) = \tanh(pz)/p$, which reduces to the familiar tanh (closely related to sigmoid) at $p=1$.
The second (``interpolated ReLU'') is $\sigma_p(z)=(1-p)z+p\max(z,0)$, which interpolates linearly between the identity at $p=0$ and the familiar ReLU at $p=1$.
These two activations exhibit interesting phenomenology and are also amenable to analytical treatment.
Two more examples, scaled sine and interpolated tanh, appear in Appendix~\ref{sec:activations}.
To highlight the role of the nonlinearity, we write the activation function as 
\begin{equation}
    \sigma_{p} (z) = z + g(p) \chi(z) + O(g^2),
\end{equation}
where $g(p)$ is a power of $p$, and $\chi(z)$ depends only on $z$.
For scaled tanh, $g(p) = p^2$ and $\chi(z) = -z^3/3$; for interpolated ReLU, $g(p) = p$ and $\chi(z) = \max (-z,0)$.

To analyze how nonlinearity affects the performance of neural networks, we trained MLPs on the KMNIST character-classification task~\cite{clanuwat_kmnist_2018}. We use KMNIST rather than the more familiar MNIST because a linear model already performs well on MNIST, whereas on KMNIST it substantially underperforms a full neural network, such that performance is sensitive to the use of nonlinearity.
Each network was trained from random initialization with a fixed value of the nonlinearity parameter $p$, for a fixed number of epochs. 
Surprisingly, Fig.~\figref{fig:onset}{b} demonstrates that the test accuracy and loss remain almost fixed at their linear, $p=0$ values, until a finite threshold of nonlinearity $p_{*}$. 
Even though the network is capable of realizing a nonlinear function, only at $p>p_{*}$ does it start \emph{utilizing} this nonlinearity.
This behavior, demonstrated in Fig.~\figref{fig:onset}{b} with the scaled tanh activation, is qualitatively observed across datasets and activation families; only the quantitative value of $p_{*}$ varies across different examples (see Appendix~\ref{sec:examples}).

The performance metrics establish the threshold behavior, but are an indirect measure of the utilization of nonlinearity.
To probe this utilization directly, we define the \emph{nonaffine fraction} $M$ of the learned function $f$ as the root-mean-square residual of its best affine fit divided by the standard deviation of $f$,
\begin{equation}
    M^2 = \frac{\mathbb E \left[ (f - \Pi_{\text{aff}} f)^2 \right]}{\mathbb E \left[ (f - \mathbb E[f])^2 \right]},
\end{equation}
where $\Pi_{\text{aff}}$ is the projector onto the space of affine functions, and $\mathbb E [\cdot]$ is the population average.
We notice that $M^2 = 1-R^2$ where $R^2$ is the coefficient of determination of the best affine fit of the learned function, so $R^2=1$, or $M=0$, corresponds to a perfectly affine function. 
In other words, $M$ is a direct measure of the learned utilization of nonlinearity.
We stress that $M$ is not a unique measure of nonlinearity, and that we adopt it for the convenient interpretation it offers. No symmetry requires $M$ to vanish for $p<p_*$.

Figure~\figref{fig:onset}{c} tracks the evolution of $M$ with $p$, for the same KMNIST classification task. 
It exhibits the same threshold behavior seen in the performance metrics, Fig.~\figref{fig:onset}{b}, with $M$ remaining close to zero for a finite range of $p$.
Additionally, we find that for $p<p_{*}$, $M\propto p^2$.
We derive the origin of this background in Sec.~\ref{sec:onset-analytics}: below the onset, the network stays close to a linear network trained from the same initialization, and the activation adds to it a nonlinear correction of order $g=p^2$.
Observing this threshold behavior with a performance-agnostic metric raises the question of whether the phenomenon can be understood analytically, regardless of task- or network-specific details.

\section{Analytical approach for the onset}\label{sec:onset-analytics}
We now turn to the neural tangent kernel (NTK) formalism~\cite{jacot_ntk_2018,lee_wide_2020,roberts_principles_2022} in the limit of an infinitely wide network to gain complementary analytical insights.
The essence of this framework is constructing a kernel, and thereby deriving the network's decision rule, from derivatives of the output function with respect to the trainable parameters.
Under gradient flow on the population-averaged squared loss, this kernel, $\Theta(x,x')$, dictates how the prediction $f(x)$ evolves toward the target $y(x)$,
\begin{equation}\label{eq:ntk_flow_main}
    \dot f(x)=-\mathbb E_{x'}\!\left[\Theta(x,x')\bigl(f(x')-y(x')\bigr)\right],
\end{equation}
where $\mathbb E_{x'}$ averages over the inputs.
In the infinite-width limit, the law of large numbers renders the NTK expressible in terms of statistical averages involving the activations, and it becomes a \emph{deterministic} function of the inputs.
It also stays fixed during training~\cite{jacot_ntk_2018,lee_wide_2020}, so Eq.~\eqref{eq:ntk_flow_main} is a linear equation for $f$.
The kernel is that of the same MLP, with $L$ hidden layers and activation $\sigma_p$ (but without biases), so the main simplification is the infinite width.
For our activations, $\sigma_{p}(z)$, we can expand the NTK in powers of $p$ and isolate its leading deviation from linearity.
We carry out this expansion for any number of hidden layers in Appendix~\ref{sec:ntk}.

\subsection{Rates of linear and nonlinear modes}\label{subsec:rates}
Since Eq.~\eqref{eq:ntk_flow_main} is linear, it is natural to decompose the target and the prediction into eigenmodes of the kernel. These are functions $\varphi(x)$ that satisfy $\mathbb E_{x'}[\Theta(x,x')\varphi(x')]=\lambda\varphi(x)$,
where $\lambda$ is the rate at which the corresponding component of the target function is learned.

For analytical progress, we make two simplifying assumptions about the data. First, we normalize every input to unit root-mean-square over its $d$ features, $\frac1d\sum_{i=1}^dx_i^2=1$,
which places all inputs on the sphere of radius $\sqrt d$ in $\mathbb R^d$. The kernel then depends only on the normalized, feature-wise overlap of distinct inputs, which we denote as
\begin{equation}
    c\equiv\frac{1}{d}\sum_{i=1}^dx_ix_i', \ x\neq x'.
\end{equation}
Notice that $c$ is unchanged when all inputs are rotated together. Second, since the eigenmodes depend on the input distribution as well as on the kernel, we assume that the inputs are uniformly distributed on this sphere, so that rotations leave the input distribution unchanged as well. The eigenmodes are then the $d$-dimensional spherical harmonics (Appendix~\ref{sec:eigenmodes}). The assumption of uniformly distributed data treats the details of the data distribution as inconsequential to the onset, apart from setting quantitative values such as $p_*$. We return to this point at the end of Sec.~\ref{subsec:onset_two_mode}.

Among the spherical harmonics, only the harmonics of degree zero and one are affine functions (a constant and a linear function, respectively), while all higher-order harmonics are nonlinear in their inputs and orthogonal to the affine harmonics. Since rotations map harmonics of a given degree onto one another, harmonics of the same degree share one rate, and we may align each harmonic along the first feature $x_1$, giving $\varphi_1\propto x_1$, $\varphi_2\propto x_1^2-1$, and $\varphi_3\propto x_1^3-3dx_1/(d+2)$.
Understanding the onset then becomes a question about rates, namely how fast the nonlinear, high-order harmonics are learned compared with the linear ones for a given $p$.

The structure of the kernel at small $g$ reveals the salient physics, and it can be seen before carrying out the expansion.
The kernel is built from Gaussian averages over the preactivations $u$ and $u'$ of a neuron for the two inputs, and each such average involves two activations, $\mathbb E[\sigma_p(u)\sigma_p(u')]$, or their two derivatives.
We split $\sigma_p(u)$ into its linear part and a remainder $r(u)$ orthogonal to it, which is $O(g)$.
A cross term such as $\mathbb E[u\,r(u')]$ then reduces to $c\,\mathbb E[u'r(u')]$, which vanishes by orthogonality (deeper layers work the same way, with their preactivation correlation in place of $c$).
The remainder therefore enters the kernel only through its square, at $O(g^2)$.
The full expansion (Appendix~\ref{sec:ntk}) confirms the leading form of the NTK for both activations:
\begin{equation}\label{eq:ntk_main}
    \begin{split}
    \Theta(c)&=(L+1)\left[1+O(g)\right]c\\
    &\quad+\frac{L(L+1)}{2}\,g^2\,\Theta_{\rm nl}(c)+O(g^3).
    \end{split}
\end{equation}
The first term is the kernel of the linear network, to which each of the $L+1$ weight matrices contributes $c$; nonlinearity only renormalizes its coefficient.
The second term is the leading nonlinear part.
For scaled tanh, $\Theta_{\rm nl}(c)=8c^3/3$: the activation is odd, and its first correction to the identity is cubic.
For interpolated ReLU, $\Theta_{\rm nl}(c)=[\sqrt{1-c^2}+2c\arcsin c]/(2\pi)$, an even function whose first non-affine term is quadratic.

This split of the kernel carries over directly to the rates. The linear part acts on an eigenmode $\varphi(x)$ as $\mathbb E_{x'}[c\,\varphi(x')]=x^\top\mathbb E_{x'}[x'\varphi(x')]/d$, which vanishes for every harmonic of degree other than one by orthogonality. The linear mode is learned through the full $O(1)$ linear part, whereas a nonlinear mode is learned only through the $O(g^2)$ part (Appendix~\ref{sec:two_mode}),
\begin{equation}\label{eq:rates_main}
    \lambda_1=\frac{L+1}{d}\left[1+O(g)\right],\qquad \lambda_k=\mu_k\,g^2+O(g^3).
\end{equation}
Here $\varphi_k$ is the nonlinear mode with the largest rate, which we call the leading channel of the activation, and $\mu_k>0$. For scaled tanh, the cubic $\Theta_{\rm nl}$ selects $k=3$, with $\mu_3=8L(L+1)/[d(d+2)(d+4)]$.
For interpolated ReLU, the quadratic term of $\Theta_{\rm nl}$ selects $k=2$~\footnote{We keep $d$ fixed throughout. The rates also carry powers of $1/d$, with $\lambda_k/\lambda_1\propto L\,g^2/d^{k-1}$, which enter only through the prefactor $\mu_k$. They therefore shift $p_*$ but not its scaling with $T$.}.
We therefore conclude that the nonlinear component of the target is learned \emph{parametrically slower} than the linear one~\footnote{Here ``learned'' refers to the output function. In this limit the kernel, and with it the network's internal features, stays fixed during training, while the output approaches the target one mode at a time.}.

\subsection{The onset in a two-mode model}\label{subsec:onset_two_mode}
We now use the NTK to get closed-form expressions for the network's nonlinearity, in a simplified setting where the problem is directly decomposed into linear and nonlinear parts.
We choose the target function to be $y(x) =  A_1 \varphi_1 (x) + A_k \varphi_k (x)$, where $\varphi_1, \varphi_k$ are two orthogonal eigenmodes of the NTK, normalized to unit norm.
Recall that $\varphi_1$ is linear, whereas $\varphi_k$ is the leading nonlinear channel for our choice of target.
Since we have deliberately chosen a task that is simply decomposed into two NTK eigenmodes, and since we assume zero initial outputs, the NTK dynamics cannot generate other channels~\footnote{Notice that Gaussian initialization does not give zero outputs, but subtracting a frozen copy of the initial output implements this without changing the kernel.}.
This means that the output takes the form $f(x, t) = a_1 (t) \varphi_1 (x) + a_k (t) \varphi_k (x)$, and the coefficients follow the simple dynamics $\dot{a}_j (t) = \lambda_{j} (A_j - a_j)$, where $j=1,k$ and $\lambda_{j}$ is the NTK eigenvalue of the $j$th eigenmode.
Since these differential equations are linear and decoupled, solving them is straightforward and leads to exponential time dependence, $a_j(t)=A_j(1-e^{-\lambda_jt})$.
A target with more nonlinear modes would add channels of the same form, each evolving independently; we keep a single one for simplicity.

The remaining part is making contact with the nonaffine fraction $M$.
Using the closed-form expressions for the time dependence of the coefficients, and noting that $1 - \Pi_{\text{aff}}$ simply removes the $\varphi_1$ component, we find that
\begin{equation}\label{eq:M_onset_simplified}
    M^2 (t) = \frac{A_k^2 (1 - e^{-\lambda_k t})^2}{A_1^2 (1 - e^{-\lambda_1 t})^2 + A_k^2 (1 - e^{-\lambda_k t})^2}.
\end{equation}
$M$ approaches $A_k/\sqrt{A_1^2+A_k^2}$ at long times, once the network has learned the target.

A network trained for a finite budget $T$ is described by Eq.~\eqref{eq:M_onset_simplified} at $t=T$, and the separation of rates in Eq.~\eqref{eq:rates_main} turns it into a threshold in $p$. Once $\lambda_1T\gg1$, the linear mode has been learned, and $M$ depends on $p$ only through the learned fraction of the nonlinear mode,
\begin{equation}\label{eq:recruit_main}
    \frac{a_k(T)}{A_k}=1-e^{-\lambda_kT}\simeq1-\exp\left[-\mu_kTg^2(p)\right].
\end{equation}
This fraction stays close to zero as long as $\mu_kTg^2\ll1$, and approaches one when $\mu_kTg^2\gg1$.
Any finite training budget $T$ therefore leads to a threshold-like behavior, as shown in Fig.~\figref{fig:onset}{d}.
Since $M$ increases monotonically with $a_k(T)$, it crosses any fixed threshold below its final value where the exponent is of order one, $g^2(p_*)\sim1/(\mu_kT)$. Writing $g=p^n$, with $n=2$ for scaled tanh and $n=1$ for interpolated ReLU, we find
\begin{equation}\label{eq:onset_exponent_main}
    p_*\propto T^{-m},\qquad m=\frac{1}{2n}.
\end{equation}
The onset therefore drifts to smaller $p$ as the budget grows, as $T^{-1/4}$ for scaled tanh and as $T^{-1/2}$ for interpolated ReLU.
Notice that the $p\to0$ and $T\to\infty$ limits do not commute: taking $p\to0$ first gives $M\to0$ for all $T$, whereas taking $T\to\infty$ and only then $p\to0$ yields a finite value of $M$.
The uniform sphere is a simplifying assumption: real data are not isotropically distributed, and their nonlinear content does not lie in a single spherical harmonic. The uniform-sphere assumption is nevertheless sufficient to capture the phenomenology. The same threshold appears across image and tabular data (Appendix~\ref{sec:examples}), and the predicted exponent is recovered for Gaussian inputs with an engineered target (Appendix~\ref{sec:engineered}). This suggests an onset phenomenology that is universal across sufficiently large data sets, with the details of the data distribution entering only through $p_*$~\footnote{The exponents in Eq.~\eqref{eq:onset_exponent_main} are derived within the NTK description, i.e., gradient flow on the squared loss at infinite width. Outside this regime, the exponents can in general depend on the optimizer, hyperparameters, and other details of the training configuration. The existence of an onset at a fixed training budget, by contrast, appears in every task and activation we tested.}.

\subsection{Nonlinearity below the onset}
The analytical understanding for the behavior for $p<p_{*}$ follows more generally, without any need for the approximations associated with NTK (Appendix~\ref{sec:background}).
To this end, we compare two finite-width networks trained from the same initialization, one at $p=0$ and the other at small $p>0$.
Changing $p$ has two effects: it changes the weights reached at time $T$, and it affects the output of each neuron (the readout).
The weight change is $O(g)$; plugging in these updated weights but keeping $p=0$ at the readout still amounts to evaluating an affine function, so it does not contribute to $M$ at $O(g)$.
However, the readout effect does contribute at $O(g)$, and we can calculate it using the weights learned by the $p=0$ network and just placing $p>0$ at the readouts.

Expanding every activation as $\sigma_p(z)=z+g\chi(z)+O(g^2)$, the output becomes $f=f_{\rm lin}+g\Phi+O(g^2)$.
Here $f_{\rm lin}$ is the affine function computed by the linear network, and $\Phi$ collects the corrections.
The projection $1-\Pi_{\rm aff}$ removes $f_{\rm lin}$, and we find
\begin{equation}\label{eq:background_main}
    M=g\,\frac{\|(1-\Pi_{\rm aff})\Phi\|}{\|f_{\rm lin}-\mathbb E[f_{\rm lin}]\|}+O(g^2),
\end{equation}
where $\|h\|^2=\mathbb E[h^2]$, and both $\Phi$ and $f_{\rm lin}$ are evaluated with the weights of the linear network at time $T$.
The leading term is linear in $g$, as expected from an activation that deviates from the identity at $O(g)$.
For scaled tanh, $g=p^2$, explaining the $p^2$ dependence of $M$ in the small-$p$ regime shown in the inset of Fig.~\figref{fig:onset}{c}.

\begin{figure*}
    \centering
    \includegraphics[width=\textwidth]{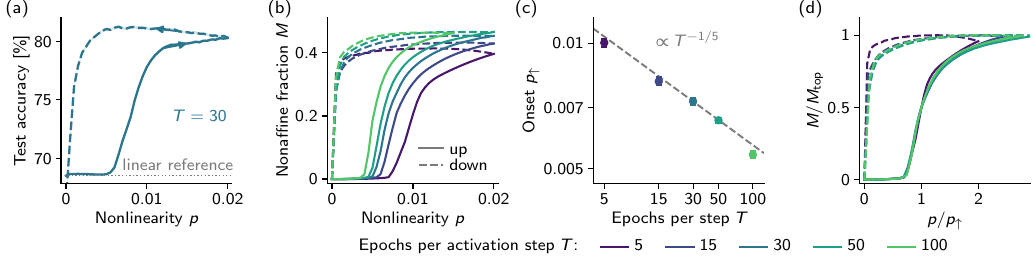}
    \caption{
    (a)~Training for fixed nonlinearity $p$, saving the weights as a checkpoint, then increasing $p$ and training again, gives the upsweep trajectory with the familiar threshold behavior. However, when starting from large $p$ and downsweeping, the network reaches higher accuracy at every value of $p$.
    (b)~For the same upsweep and downsweep trajectories, the nonaffine fraction $M$ also exhibits a hysteresis loop, whose width depends on the number of training epochs per step $T$.
    (c)~The extracted upsweep onset point $p_{\uparrow}$ falls as $T^{-1/5}$.
    (d)~When the loops of (b) are rescaled by $p_{\uparrow}$ and their maximal nonlinearity $M_{\text{top}}$, they nearly collapse onto one master loop.
    }
    \label{fig:hysteresis}
\end{figure*}

\section{Hysteresis phenomenology}\label{sec:hysteresis-phenomenology}
As noted previously, the onset phenomenology is reminiscent of a thermodynamic phase transition (see Appendix~\ref{sec:thermo} for finite-width scaling and a field conjugate to $M$). However, the underlying dynamics is inherently out of equilibrium, raising conceptual problems with this analogy. Moreover, we also find inconsistencies between some of our empirical findings and the expected behavior for phase transitions.
So far we have presented results for training networks with different $p$ starting from some random initialization. We now turn to directly testing memory effects in the system by considering the trajectory dependence.

Our protocol for testing trajectory dependence is training the network from random initialization at some fixed initial $p$, then recording the weights, and retraining the network at the next value of $p$ \emph{starting from those saved weights}~\cite{yang_homotopy_2025}.
Each intermediate network is trained for $T$ epochs. 
Since the increments $\Delta p$ are small, this is a way for the next network to retain memory of the training of the previous one.
We perform these sweeps in two directions, once going up from $p=0$, and once starting at some finite $p>p_{*}$ and moving down to $p=0$, as shown in Fig.~\figref{fig:hysteresis}{a}.
The upsweep exhibits the familiar threshold behavior we previously observed.
However, the downsweep shows starkly different behavior, where the performance remains well above the linear baseline for smaller values of $p$.
This can also be observed in the nonaffine fraction $M$, shown in Fig.~\figref{fig:hysteresis}{b}: the utilization of nonlinearity in the downsweep persists even for $p$ well below $p_{*}$, almost down to $p=0$.

The observed hysteresis loop indicates that the trajectory has a strong effect on the training outcome.
For a fixed value of $p$, we observe two distinct networks in the two branches.
One might be tempted to ascribe this behavior to bistability, i.e., two minima in the effective free energy describing the system.
However, scaled tanh at $p>0$ can be mapped by a simple rescaling to the plain tanh activation ($p=1$) without changing any prediction.
For a single neuron, $a\tanh\bigl(p(wx+b)\bigr)/p=(a/p)\tanh(pw\,x+pb)$; in a deep network, we multiply the first-layer weights and all hidden biases by $p$, and divide the output weights by $p$ (Appendix~\ref{sec:rescaling}).
Since this map is invertible for $p>0$, all scaled tanh networks with $p>0$ have equivalent (unregularized) loss landscapes.
This rules out the possibility of a $p$-dependent loss minimum as the reason for the hysteresis.

The specific details of the hysteresis loop depend on $T$, as demonstrated in Fig.~\figref{fig:hysteresis}{b}. 
In particular, $p_{\uparrow}$, the location of the onset on the upsweep branch, shifts with $T$.
Here, $p_{\uparrow}$ is defined as the first upsweep crossing of $M_{\text{top}}/2$, where $M_{\text{top}}(T)$ is the highest $M$ reached on either branch for a given $T$.
Extracting its $T$-dependence numerically reveals $p_{\uparrow} \propto T^{-1/5}$; see Fig.~\figref{fig:hysteresis}{c}.
Interestingly, when we rescale each $p$ axis by its corresponding $p_{\uparrow}(T)$, and rescale its $M$ axis by $M_{\text{top}}(T)$, we find that all hysteresis loops nearly collapse onto a single universal curve, shown in Fig.~\figref{fig:hysteresis}{d}.
Appendix~\ref{sec:hysteresis} shows that interpolated ReLU also forms a loop, and that wider networks trace nearly the same loop at smaller $p$.
Notably, we find that (for scaled tanh) width $N$ and training budget $T$ play an analogous role, and the empirically extracted scaling variable is $TN^{\zeta}$, with the exponent $\zeta \approx 0.64$ (see Appendix~\ref{sec:fss} for networks trained from initialization, and Appendix~\ref{sec:loops_widths} for the sweeps).
The step size $\Delta p$ matters mainly through the sweep rate $\Delta p/T$ (Appendix~\ref{sec:loops_step_size}).
We also note that training at fixed $p$ gives us a direct test of whether the two branches are stable. For scaled tanh, further training moves nearly linear networks toward the nonlinear branch (Appendix~\ref{sec:branches}). The loop thus exhibits hysteresis without the bistability expected at a first-order thermodynamic transition.

\section{Origin of the hysteresis}\label{sec:hysteresis-origin}
The scaling collapse of the hysteresis plots can be explained by appealing to a simplified model.
We take the same target as in the onset model, $y(x) = A_1 \varphi_1 (x) + A_k \varphi_k (x)$, where $\varphi_1$ is linear in the input and $\varphi_k$ is a unit-norm nonlinear function orthogonal to it.
We fit this target using a combination of a linear pattern and a single matched nonlinear pattern whose coefficient is governed by $g(p) = p^n$.
For scaled tanh, $n=2$ describes the leading cubic correction of neurons whose input weights are fixed.
Assuming, in accordance with our previous results, that the linear pattern relaxes quickly, the task reduces to fitting the nonlinear pattern.
The prediction is $f(x) = A_1 \varphi_1 (x) + a_k \varphi_k (x)$, where $a_k = p^n w$ and the readout $w$ is a trainable parameter.
The mean-squared-error loss is then ${\cal L} = (A_k - p^n w)^2/2$.
It has a unique minimum in $w$ for every $p>0$, at $w_*=A_k/p^n$, yet we will now show that training can still exhibit hysteresis, with the memory carried by the trained weight $w$.

To study memory effects, we endow the nonlinearity with time dependence, $p \to p(t)$. 
Under gradient flow with learning rate $\eta$, the dynamics of the readout is given by $\dot{w} = -\eta (\partial{\cal L} / \partial w) = \eta p^n (A_k - a_k)$.
By the chain rule, the full coefficient of the nonlinear pattern evolves as
\begin{equation}\label{eq:db_dt}
    \dot{a}_k = n \frac{\dot{p}}{p} a_k + \eta p^{2n} (A_k - a_k).
\end{equation}
At fixed $p$ only the second term remains, and Eq.~\eqref{eq:db_dt} reduces to the dynamics of the nonlinear channel in the onset model, with $\lambda_k = \eta g^2(p)$.
The first term is the new ingredient: changing $p$ changes the output even at fixed weights, before any training takes place.
This is why we follow the weight $w$ rather than the coefficient $a_k$.
We adopt a linear upsweep protocol of constant $\dot{p}=v>0$, with $v = \Delta p/T$ where $T$ is the corresponding training time (analogous to $T$ of our empirical stepwise sweep protocol).
This makes time differentiation equivalent to $v\,d/dp$, so we can rewrite Eq.~\eqref{eq:db_dt} using the rescaled dimensionless variables $\xi=p/p_{0}$, $h = a_k/A_k$, $p_{0} = (v/\eta)^{1/(2n+1)}$:
\begin{equation}\label{eq:rescaled_sweep}
    \frac{dh}{d\xi} = \frac{n}{\xi} h + \xi^{2n} (1 - h).
\end{equation}
This rescaled equation does not contain the sweep speed, so even without solving it explicitly, we find that the only scale for $p$ is $p_{0}$~\cite{berglund_memory_1999}. 
Therefore, for any reasonable definition of $p_{\uparrow}$ (e.g., first crossing of half the target), we get $p_{\uparrow} \propto p_{0} \propto T^{-1/(2n+1)}$.
For a scaled-tanh-like activation ($n=2$), this model predicts $p_{\uparrow} \propto T^{-1/5}$, in agreement with our empirical findings shown in Fig.~\figref{fig:hysteresis}{c}.
This exponent differs from $m=1/(2n)$ found for training from initialization at fixed $p$, because training accumulates along the sweep~\cite{patron_kinetic_2024}.
To see this, consider the upsweep while $a_k\ll A_k$. The readout then grows at the rate $\dot w\approx\eta p^nA_k$, independently of $w$, and a network that reaches $p$ has been trained at every smaller $p'$ for a time $dp'/v$. Adding up these contributions,
\begin{equation}\label{eq:sweep_accumulated_main}
    \frac{a_k}{A_k}\approx\frac{\eta p^n}{v}\int_0^pp'^n\,dp'=\frac{\eta p^{2n+1}}{(n+1)v}.
\end{equation}
A network trained from initialization at fixed $p$ instead has $a_k/A_k\approx\eta p^{2n}T$. The sweep therefore acts as an effective training time $p/[(n+1)v]$, which itself grows with $p$, and this additional factor of $p$ changes the exponent from $1/(2n)$ to $1/(2n+1)$.
The sweep exponent is thus itself a manifestation of memory.

We can directly solve the rescaled equation~\eqref{eq:rescaled_sweep} on both the upsweep and downsweep branches.
On the downsweep, $\dot{p}=-v$ flips the sign of the second term in Eq.~\eqref{eq:rescaled_sweep}, and the initial condition is the top of the upsweep. In the closed-form solutions, derived in Appendix~\ref{sec:sweep_model}, the downsweep forgets where it turned, so the loops collapse as in Fig.~\figref{fig:hysteresis}{d}.
We find that, at the same small $p$, the rescaled variables on the two branches obey $h_{\downarrow}/h_{\uparrow} \approx C(n + 1) \xi^{-(n+1)}$ for some constant $C$.
This explicitly shows memory in this simplified model.
The two powers of $\xi$ have a simple origin. On the upsweep, $h_\uparrow\approx\xi^{2n+1}/(n+1)$ is the accumulated training of Eq.~\eqref{eq:sweep_accumulated_main}, written in the rescaled variables. On the downsweep, $\xi\ll1$ means that the time $p/v$ needed to go from $p$ to zero is short compared with the learning time $1/(\eta p^{2n})$ at $p$. The readout therefore hardly changes below $\xi\sim1$, and $a_k=p^nw$ decreases only because the amplitude $p^n$ does, giving $h_\downarrow\approx C\xi^n$, with $C$ the rescaled readout $p_0^nw/A_k$ carried down to $p=0$. To keep $a_k=A_k$, the readout would have to follow $w_*=A_k/p^n$, which diverges as $p\to0$, and training at a vanishing rate cannot keep up.
Both branches vanish at $p=0$, so the loop closes without any minimum of the loss disappearing.

\begin{figure}[t!]
    \centering
    \includegraphics[width=\columnwidth]{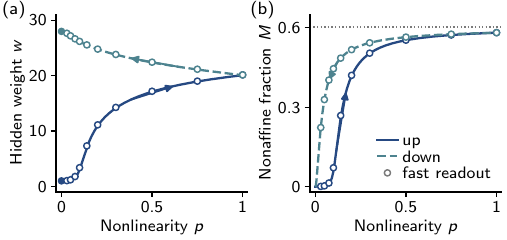}
    \caption{Hysteresis in a single scaled-tanh neuron.
    (a)~Hidden weight $w$ of a neuron trained to fit $\mathrm{sign}(x)$ for standard Gaussian inputs. We sweep $p$ from 0 to 1 (solid) and back to 0 (dashed) at $|\dot p|=10^{-4}$.
    (b)~The larger hidden weight on the downsweep gives a larger nonaffine fraction $M$ at the same $p$.
    The dotted line marks the nonlinearity of the sign target, $\sqrt{1-2/\pi}$.
    In both panels, the curves come from numerically integrating the gradient flow for both weights. The fast-readout approximation (open circles) closely follows both branches.
    }
    \label{fig:hidden_memory}
\end{figure}

This readout model thus reproduces the budget dependence of the upsweep and the collapse of the loops. Its loop, however, differs from the measured ones: its upsweep overshoots the target, and its loop is narrower than the measured ones (Appendix~\ref{sec:sweep_model_limits}).
We now write down a concrete model that captures the qualitative form of the hysteresis loop.

Consider a scalar input $x$ drawn from a standard Gaussian distribution, with the target $y(x) = \text{sign}(x)$.
As a model we take a single scaled-tanh neuron, $f(x) = a \tanh(p w x)/p$, with both the weight $w$ and the readout $a$ trainable.
As before, we use gradient flow to minimize the mean squared error ${\cal L} = \mathbb{E}[(f(x) - y)^2]/2$.
One can show that the best linear fit ($p=0$) under this loss with $w=1$ is $a=\sqrt{2/\pi}$.
Starting from this point, we linearly increase $p(t)$ from 0 to 1, and then reverse. 
The dynamics of $w(t)$ can be found numerically, and it is shown in Fig.~\figref{fig:hidden_memory}{a}, exhibiting a strong memory effect: at the same $p$, the hidden weight $w$ is larger on the downsweep than on the upsweep.

Figure~\figref{fig:hidden_memory}{b} shows the resulting hysteresis loop in $M$, obtained by numerically integrating the gradient flow for both weights.
The overall factor $a/p$ cancels from $M$, so $M$ depends only on $pw$.
As $pw$ increases, $\tanh(pwx)$ approaches the sign target and $M$ increases monotonically toward the target's nonaffine fraction.
Thus $M$ cannot overshoot this value, regardless of how the weights evolve.
To understand why the branches stay ordered, we analytically consider a \textit{fast-readout approximation}, in which $a$ tracks the loss minimum at each $(p,w)$.
At fixed $p$ and $w$, the loss is quadratic in $a$, and the readout relaxes toward its optimum at the rate $\eta\,\mathbb E[\phi^2]$, where $\phi(x)=\tanh(pwx)/p$. When this is fast compared with the change of $w$, the hidden weight moves on the reduced loss $\mathcal L_{\rm red}=\min_a\mathcal L$. This depends only on $\rho=pw$,
\begin{equation}\label{eq:neuron_V_main}
    \mathcal L_{\rm red}(\rho)=\frac12\left[1-\frac{\mathbb E[\tanh(\rho|x|)]^2}{\mathbb E[\tanh^2(\rho x)]}\right].
\end{equation}
Since $\partial\mathcal L/\partial a=0$ at the optimal readout, $w$ follows its own gradient flow evaluated there, $\dot w=-\eta\,p\mathcal L_{\rm red}'(pw)$.
For the sign target, this minimized loss decreases as $pw$ increases (as we prove in Appendix~\ref{sec:neuron_model}), so gradient flow increases $w$ on \emph{both} sweeps.
The downsweep therefore reaches the same $p$ with a larger $w$ and hence a larger $M$.
This argument requires only $\dot w>0$ at every positive $p$, so the ordering holds for any sweep speed, turning point, or stepwise protocol.
The loop closes at $p=0$, where $f(x)=awx$ is linear even though $w$ remains large.
Here $p$ sets how strongly the stored hidden scale is expressed in the output, similar to how $p^n$ does for the stored readout in the readout model.

The single neuron, however, has a budget dependence different than the readout model.
While the neuron is nearly linear, the reduced loss is $\mathcal L_{\rm red}(\rho)\approx\mathcal L_{\rm red}(0)-2\rho^2/(3\pi)$, and the reduced dynamics becomes $\dot w\approx(4\eta/3\pi)\,p^2w$: training amplifies the hidden scale exponentially, at a rate set by $p^2$. At small $pw$, $M\approx\sqrt{2/3}\,(pw)^2$, the single-neuron version of the $p^2$ background of Fig.~\figref{fig:onset}{c}, so this growth turns the background into a rapid rise once $pw$ becomes of order one. On an upsweep at speed $v$, $\ln w$ grows as $p^3/v$, so the rise occurs at $p_\uparrow\propto v^{1/3}$ up to a logarithm, rather than at the $v^{1/5}$ of the readout model and of our measurements. Since the hidden scale keeps growing with the time spent on the sweep, the loops at different speeds also do not collapse (Appendix~\ref{sec:neuron_growth}). The two models therefore capture complementary features of our empirical results.

\section{Conclusion}\label{sec:conclusion}

We have shown that delayed utilization of nonlinearity in neural networks is a general phenomenon occurring across datasets and activations, and it charts the practical limitations of the universal approximation theorem. 
The nonaffine fraction $M$ lets us track this delay during training.
Despite this phenomenon's apparent similarity to a thermodynamic phase transition, it is better described in terms of its dynamics, as we demonstrate with analytically tractable models: nonlinear features are learned parametrically slower than linear ones, so the threshold is set by the training budget.
We find strong memory effects and trajectory dependence, manifesting as a closed \emph{hysteresis loop} in both the test metrics and the nonaffine fraction $M$.
This is a clean example of hysteresis without bistability, and our analytical models trace its origin to slowly trained weights.

The analytical control offered by the near-linear limit suggests several natural extensions of this work.
Finding a single model that captures all the salient features of the hysteresis, including the training budget dependence, the collapse of the loops, and their width, i.e., the persistence of the learned nonlinearity far below the onset, remains an open problem.
Our two models already capture complementary parts of this picture: the readout model gives the budget dependence and the collapse, and the single neuron, which stores the memory in its hidden scale, gives the ordered shape of the loop.
Another natural direction concerns width.
For scaled tanh, both with and without a sweep, width and training time enter the onset through the same combination $TN^{\zeta}$.
The infinite-width kernel does not depend on $N$, so $\zeta$ is set by training at finite width, and predicting it is a sharp target for theories of feature learning at finite width.
In addition, the rescaling of Appendix~\ref{sec:rescaling} shows that networks with equivalent loss landscapes can learn nonlinear features on very different clocks, depending on the coordinates in which they are trained. Extending the rate argument to adaptive optimizers and to other parametrizations would turn the onset into a quantitative probe of how these choices shape feature learning.

Our results raise the question of how abundant the onset phenomenology is, and how universal the memory effects are.
While we have focused on the simplest nontrivial setting (MLPs), the question is of particular interest for modern architectures like convolutional networks~\cite{lecun_backpropagation_1989,lecun_gradient_1998,krizhevsky_imagenet_2012} and transformers~\cite{vaswani_attention_2017}, as it could shed analytical light on their internal dynamics.
It is also interesting to ask whether these behaviors carry over to the world of unsupervised learning, where a basic starting point could be testing for an onset in variational autoencoders~\cite{kingma_autoencoding_2014,rezende_stochastic_2014}.
The tests developed in this work could help decide whether other abrupt changes in training, such as grokking~\cite{power_grokking_2022,rubin_grokking_2024}, are thermodynamic or kinetic in origin.
Finally, while our main objective was distilling analytical insight, it is also worth asking about the practical utility of the memory behavior, and whether it can be used to reduce the nonlinearity during inference and possibly boost its efficiency.
On the downsweep, the network keeps the learned feature, and the accuracy that comes with it, far below the onset, until it loses the feature at a small but positive $p$ (Appendix~\ref{sec:branches}).
Training at a large $p$ and then annealing to a weak nonlinearity could therefore be useful where nonlinear operations are costly, such as in optical hardware~\cite{wetzstein_inference_2020}.

\begin{acknowledgments}
O.L. and D.C. are supported in part by a grant from the Department of Energy (DE-SC0026112) under the Early Career Research Program. O.L. is supported by a Bethe-KIC postdoctoral fellowship at Cornell University. A.B. was supported by a Cornell fellowship from the Cornell University Graduate School. 
We have used Claude Opus ($\leq 5.5$) and ChatGPT Sol and Astra ($\leq 6.2$) for assistance in language editing, code writing, and mathematical derivations, and we take full responsibility for the content of the manuscript.
\end{acknowledgments}

\emph{Data Availability:} The code is available on Zenodo~\cite{lesser_codebase_2026}.

\appendix
\setcounter{topnumber}{1}\setcounter{bottomnumber}{0}\setcounter{dbltopnumber}{1}

%%%%%%%%%%%%%%%%%%%%%%%%%%%%%%%%%%%%%%%%%%%%%%%%%%%%%%%%%%%
\section{Activation functions}\label{sec:activations}

We consider activations that are ``close'' to being linear. All of them are controlled by a parameter $0\le p\le1$, such that at $p\to0$ they reduce to the identity, $\lim_{p\to0}\sigma_p(z)=z$. At small $p$, we expand the activation in powers of $p$ as
\begin{equation}
    \sigma_p(z)=z+g(p)\chi(z)+O(g^2),
    \label{eq:activation_expansion}
\end{equation}
where $g(p)$ is a power of $p$, and $\chi(z)$ depends only on $z$. Table~\ref{tab:activations} lists the activations we use.
In scaled tanh and scaled sine, $p$ rescales the argument, $\sigma_p(z)=\sigma(pz)/p$. Both functions are odd, so their first correction to the identity is cubic in $z$, and $g=p^2$. In interpolated ReLU and interpolated tanh, $p$ mixes the identity with a nonlinear function, $\sigma_p(z)=(1-p)z+p\,\sigma(z)$. The expansion then ends at first order, with $g=p$ and $\chi(z)=\sigma(z)-z$.

\begin{table}[h]
\caption{\label{tab:activations}Activation functions and their expansion, Eq.~\eqref{eq:activation_expansion}.}
\begin{ruledtabular}
\begin{tabular}{llll}
Name & $\sigma_p(z)$ & $g(p)$ & $\chi(z)$ \\
\hline
Scaled tanh & $\tanh(pz)/p$ & $p^2$ & $-z^3/3$ \\
Scaled sine & $\sin(pz)/p$ & $p^2$ & $-z^3/6$ \\
Interpolated ReLU & $(1-p)z+p\max(z,0)$ & $p$ & $\max(-z,0)$ \\
Interpolated tanh & $(1-p)z+p\tanh z$ & $p$ & $\tanh z-z$ \\
\end{tabular}
\end{ruledtabular}
\end{table}

%%%%%%%%%%%%%%%%%%%%%%%%%%%%%%%%%%%%%%%%%%%%%%%%%%%%%%%%%%%
\section{Onset across tasks and activations}\label{sec:examples}

\begin{figure*}[t]
    \centering
    \includegraphics[width=\textwidth]{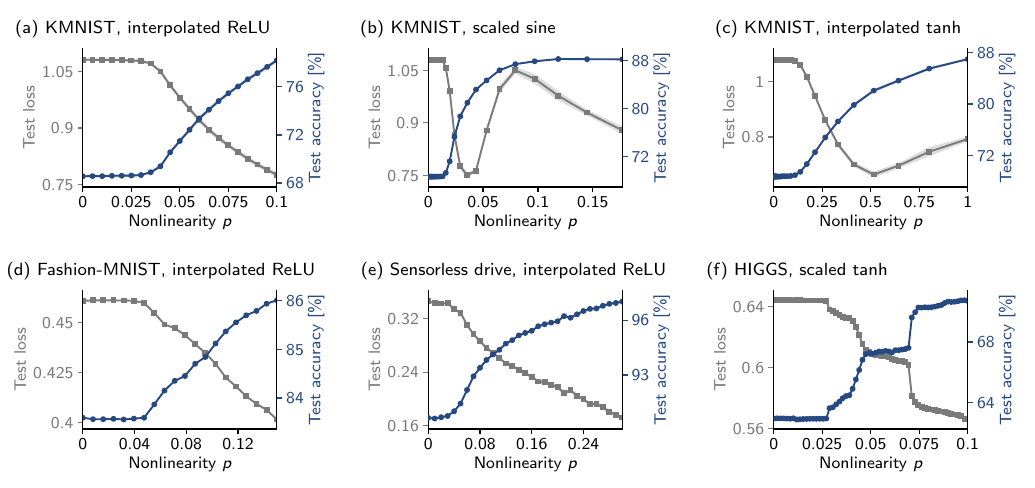}
    \caption{
    Onset across tasks and activations. Test loss (gray squares, left axes) and test accuracy (blue circles, right axes) of networks trained from initialization at each value of $p$, as in Fig.~\figref{fig:onset}{b}. All networks have two hidden layers of width 128.
    (a)~Interpolated ReLU on Kuzushiji-MNIST (KMNIST)~\cite{clanuwat_kmnist_2018}, 25 seeds.
    (b)~Scaled sine on KMNIST, 15 seeds.
    (c)~Interpolated tanh on KMNIST, 15 seeds.
    (d)~Interpolated ReLU on Fashion-MNIST~\cite{xiao_fashion_2017}, one seed, 40 epochs.
    (e)~Interpolated ReLU on the sensorless drive diagnosis data~\cite{bator_sensorless_2015}, 20 seeds.
    (f)~Scaled tanh on HIGGS~\cite{baldi_searching_2014}, one seed.
    Training lasts 30 epochs unless stated otherwise. Shading denotes one standard error across seeds.}
    \label{fig:examples}
\end{figure*}

In Fig.~\ref{fig:examples} we repeat the experiments outlined in Fig.~\figref{fig:onset}{b} for three more activation functions on KMNIST and for three other tasks: Fashion-MNIST images and two tabular data sets, one of them (HIGGS) a binary task.
In every case, the test loss and accuracy stay very close to their linear ($p=0$) values up to a finite $p$.
Above the onset, the test loss of scaled sine and interpolated tanh passes through a minimum and then rises, while the training loss keeps decreasing and the test accuracy keeps increasing or saturates. This is the familiar overfitting of the cross-entropy at a fixed budget, and it occurs well above $p_*$.

All classifiers, including those of Fig.~\ref{fig:onset} of the main text, are multilayer perceptrons with trained biases. Weights are initialized from $\mathcal N(0,2/n_{\rm in})$, where $n_{\rm in}$ is the fan-in, and biases at zero. We minimize the cross-entropy with Adam~\cite{kingma_adam_2015}, learning rate $10^{-3}$, and batches of 128 inputs, which are standardized. Each value of $p$ is trained from a fresh initialization, and the seed sets both the initialization and the order of the minibatches.

A classifier has one output (logit) per class, so we generalize the definition of $M$ in the main text. We evaluate the logits on a fixed probe set of $B=2000$ test inputs and subtract from each input its mean logit across classes, since a common shift leaves the class probabilities unchanged. We denote the resulting $B\times K$ matrix by $F$, with $K$ the number of classes. On the probe set, the affine functions are spanned by the $d$ input coordinates and the constant. We denote the projector onto their orthogonal complement by $\Pi_{\rm aff}^{\perp}\equiv1-\Pi_{\rm aff}$, where $\Pi_{\rm aff}$ is the projector of the main text. Then
\begin{equation}
    M=\frac{\|\Pi_{\rm aff}^{\perp}F\|_{\rm F}}{\|F-\overline F\|_{\rm F}},
    \label{eq:M_classifier}
\end{equation}
where $\overline F$ is the mean over the probe inputs, taken separately for each class, and $\|\cdot\|_{\rm F}$ is the Frobenius norm. Equivalently, $M^2$ is the fraction of the logit variance that the best affine fit leaves unexplained, which generalizes $M^2=1-R^2$ of the main text. Writing $\tilde f_\theta(x)\in\mathbb R^K$ for the centered logits of input $x$ (a row of $F$), and fitting them with $\beta x+\beta_0$, where $\beta$ is a $K\times d$ matrix and $\beta_0\in\mathbb R^K$, we have
\begin{equation}
    \begin{gathered}
    M^2=\frac{\min_{\beta,\beta_0}\,\mathbb E_x\|\tilde f_\theta(x)-\beta x-\beta_0\|^2}{\mathbb E_x\|\tilde f_\theta(x)-\overline{\tilde f}\|^2},\\
    \overline{\tilde f}=\mathbb E_x\tilde f_\theta(x),
    \end{gathered}
    \label{eq:M_classifier_fit}
\end{equation}
where $\mathbb E_x$ averages over the probe set and $\|\cdot\|$ is the Euclidean norm on $\mathbb R^K$.

%%%%%%%%%%%%%%%%%%%%%%%%%%%%%%%%%%%%%%%%%%%%%%%%%%%%%%%%%%%
\section{NTK near the linearized limit}\label{sec:ntk}

\subsection{Gradient flow}\label{sec:ntk_flow}
For a general network, we write $f_\theta(x)$ for the prediction for input $x$ with internal parameters $\theta$. We can calculate the gradient of the prediction with respect to the \emph{parameters} (not the inputs), $\nabla_\theta f_\theta(x)$. From it, we define the neural tangent kernel (NTK) between two inputs $x$ and $x'$~\cite{jacot_ntk_2018},
\begin{equation}
    \Theta(x,x')\equiv\left[\nabla_\theta f_\theta(x)\right]^\top\left[\nabla_\theta f_\theta(x')\right].
    \label{eq:ntk_definition}
\end{equation}
Training means changing $\theta$ in a way that lowers the loss. We consider the population squared loss $\mathcal L(\theta)=\frac12\mathbb E_x[(f_\theta(x)-y(x))^2]$, where $y(x)$ is the target function, with expectations over the input distribution, and gradient flow (continuous-time gradient descent), $\dot\theta=-\nabla_\theta\mathcal L$. The prediction is then updated as
\begin{equation}
    \begin{split}
    \dot f_\theta(x)&=(\nabla_\theta f_\theta)\cdot\dot\theta\\
    &=-\mathbb E_{x'}\!\left[\Theta(x,x')\bigl(f_\theta(x')-y(x')\bigr)\right].
    \end{split}
    \label{eq:ntk_flow}
\end{equation}
The NTK is therefore a useful description of the dynamics of the network. In the ``frozen NTK'' regime, where $\Theta$ is approximately constant during training, Eq.~\eqref{eq:ntk_flow} becomes a linear equation for $f$.

\subsection{NTK for a single hidden layer}\label{sec:ntk_single}
For simplicity, we consider bias-free networks (biases do not change the order in $g$ at which nonlinear terms enter).
The ``zeroth'' layer is the input, $h_0=x\in\mathbb R^d$. We define the preactivation $z_1=W_1h_0/\sqrt d$, where $W_1$ is the weight matrix of the first layer, and the postactivation $h_1=\sigma_p(z_1)$. For a single hidden layer of width $N$, the output is $f(x)=a^\top h_1/\sqrt N$. The entries of $W_1$ and $a$ are initially independent standard Gaussian variables, and all of them train at equal rates. The factors $1/\sqrt d$ and $1/\sqrt N$ keep variances of order one.

To calculate the NTK, we need to consider the statistics of two fixed inputs $x$ and $x'$. For a single Gaussian weight row $w$, we define the preactivations
\begin{equation}
    u=\frac{1}{\sqrt d}w^\top x,\qquad u'=\frac{1}{\sqrt d}w^\top x'.
    \label{eq:preactivations}
\end{equation}
Since the pair $(u,u')$ is a linear transformation of the Gaussian $w$, the preactivations are jointly Gaussian (we do not need to assume that the \emph{inputs} are Gaussian). They have zero mean and, averaging over $w$ at fixed $x$ and $x'$, covariances
\begin{equation}
    \begin{gathered}
    q=\mathbb E[u^2]=\frac{\|x\|^2}{d},\qquad q'=\mathbb E[u'^2]=\frac{\|x'\|^2}{d},\\
    c=\mathbb E[uu']=\frac{x^\top x'}{d}.
    \end{gathered}
    \label{eq:covariances}
\end{equation}
The fixed inputs enter only through $q$, $q'$, and $c$. Let us define the Gaussian averages
\begin{equation}
    \begin{gathered}
    \mathcal C_p(q,q',c)=\mathbb E[\sigma_p(u)\sigma_p(u')],\\
    \mathcal D_p(q,q',c)=\mathbb E[\sigma_p'(u)\sigma_p'(u')].
    \end{gathered}
    \label{eq:CD}
\end{equation}
At independent Gaussian initialization, the limit $N\to\infty$ becomes simpler thanks to the law of large numbers: the sum over neurons in Eq.~\eqref{eq:ntk_definition} becomes an average over the weights, and the NTK becomes a \emph{deterministic} function of the inputs,
\begin{equation}
    \Theta_1(x,x')=\mathcal C_p(q,q',c)+c\,\mathcal D_p(q,q',c).
    \label{eq:single_layer_ntk}
\end{equation}
The first term comes from differentiating with respect to the readout weights $a$, and the second from the hidden weights $W_1$.
This averaging argument establishes the initial kernel. The fact that it remains fixed during training is an additional infinite-width result for gradient flow, with depth, data, activation, and training time held fixed as the width grows~\cite{jacot_ntk_2018,lee_wide_2020}.

\subsection{Single-layer NTK for small nonlinearity}\label{sec:ntk_small}
For simplicity, we assume that the inputs lie on the sphere of radius $\sqrt d$ in $\mathbb R^d$ (equivalently, $x/\sqrt d$ has unit norm), so that $q=q'=1$.
We now highlight the expansions and associated NTK for the representative activation functions considered in this paper.

\emph{Scaled tanh:} Set $g=p^2$. The activation expansion is
\begin{equation}
    \sigma_p(u)=\frac{\tanh(pu)}{p}=u-\frac g3u^3+\frac{2g^2}{15}u^5+O(g^3).
    \label{eq:tanh_expansion}
\end{equation}
For a standard Gaussian, we introduce the probabilists' Hermite polynomials $H_1(u)=u$ and $H_3(u)=u^3-3u$, so that $u^3=3H_1(u)+H_3(u)$: the raw cubic $u^3$ contains a linear part. For unit-variance jointly Gaussian $u$, $u'$ with correlation $c$, Hermite orthogonality says $\mathbb E[H_j(u)H_k(u')]=\delta_{jk}\,k!\,c^k$. The coefficients relevant through $g^2$ are
\begin{equation}
    \begin{split}
    \sigma_p(u)&=a_1H_1(u)+a_3H_3(u)\\
    &\quad+\text{higher-degree terms},\\
    a_1&=1-g+2g^2+O(g^3),\\
    a_3&=-\frac g3+O(g^2).
    \end{split}
    \label{eq:tanh_hermite}
\end{equation}
The linear and orthogonal cubic features have zero cross expectation, so the cubic feature enters the kernel only through $a_3^2=O(g^2)$. Since $H_k'=kH_{k-1}$, a term $a_kH_k$ contributes $k!\,a_k^2c^k$ to $\mathcal C_p$ and $k\,k!\,a_k^2c^{k-1}$ to $\mathcal D_p$, and hence $(k+1)\,k!\,a_k^2c^k$ to $\Theta_1$. The one-hidden-layer NTK is then
\begin{equation}
    \begin{split}
    \Theta_1(c)&=2a_1^2c+4(3!)a_3^2c^3+O(g^3)\\
    &=(2-4g+10g^2)\,c+\frac83g^2c^3+O(g^3).
    \end{split}
    \label{eq:tanh_single_ntk}
\end{equation}
Terms proportional to $c$ are the ``linear'' part of the NTK, and the nonlinearity can change their coefficient. The first nonlinear term in this bias-free kernel is $c^3$, which only appears at order $g^2$. Scaled tanh is odd, which excludes even powers, and its first nonzero correction to the identity is cubic.

\emph{Interpolated ReLU:} Set $g=p$ and
\begin{equation}
    \begin{gathered}
    \sigma_p(u)=(1-p)u+p\max(u,0)=a_pu+b_p|u|,\\
    a_p=1-\frac p2,\qquad b_p=\frac p2.
    \end{gathered}
    \label{eq:relu_decomposition}
\end{equation}
Then $\sigma_p'(u)=a_p+b_p\operatorname{sign}(u)$ away from $u=0$. For correlated standard Gaussians, we define~\cite{cho_kernel_2009}
\begin{equation}
    \begin{gathered}
    C_{\rm abs}(c)=\mathbb E[|u||u'|]=\frac2\pi\left[\sqrt{1-c^2}+c\arcsin c\right],\\
    C_{\rm sign}(c)=\mathbb E[\operatorname{sign}(u)\operatorname{sign}(u')]=\frac2\pi\arcsin c.
    \end{gathered}
    \label{eq:abs_sign}
\end{equation}
The mixed averages between an odd and an even function vanish under $(u,u')\mapsto(-u,-u')$. Hence $\mathcal C_p=a_p^2c+b_p^2C_{\rm abs}(c)$ and $\mathcal D_p=a_p^2+b_p^2C_{\rm sign}(c)$. The one-layer NTK is then
\begin{equation}
    \begin{split}
    \Theta_1(c)&=\left(2-2p+\frac{p^2}{2}\right)c+\frac{p^2}{4}\mathcal H(c),\\
    \mathcal H(c)&=C_{\rm abs}(c)+c\,C_{\rm sign}(c)\\
    &=\frac2\pi\left[\sqrt{1-c^2}+2c\arcsin c\right].
    \end{split}
    \label{eq:relu_single_ntk}
\end{equation}
The function $\mathcal H$ is even:
\begin{equation}
    \mathcal H(c)=\frac2\pi\left[1+\frac32c^2+\frac5{24}c^4+\dots\right].
    \label{eq:H_series}
\end{equation}
The first non-affine term is quadratic. All of the even powers enter at $O(p^2)=O(g^2)$. This one-hidden-layer, bias-free kernel has only even nonlinear channels.

\subsection{NTK for multiple hidden layers}\label{sec:ntk_deep}
We now consider a network with $L$ hidden layers of width $N$, using
\begin{equation}
    z_\ell=\frac{1}{\sqrt N}W_\ell h_{\ell-1},\qquad h_\ell=\sigma_p(z_\ell),\qquad \ell\ge2,
    \label{eq:deep_network}
\end{equation}
and $f=a^\top h_L/\sqrt N$. The entries of each $W_\ell$ are initially independent standard Gaussians, and all weights and the readout train at equal rates. To calculate the infinite-width NTK, we derive recursion relations. We define $S_\ell(x,x')$ as the uncentered second moment of the activations after layer $\ell$, starting with $S_0(x,x')=x^\top x'/d$. At initialization, conditioned on the preceding activations, each new weight row gives a new Gaussian preactivation pair. At layer $\ell$, we therefore evaluate $\mathcal C_p$ and $\mathcal D_p$ with
\begin{equation}
    \begin{gathered}
    q=S_{\ell-1}(x,x),\qquad q'=S_{\ell-1}(x',x'),\\
    c=S_{\ell-1}(x,x'),
    \end{gathered}
    \label{eq:layer_covariances}
\end{equation}
which gives $S_\ell(x,x')=\mathcal C_p(q,q',c)$ and $D_\ell(x,x')=\mathcal D_p(q,q',c)$.

To understand how the recursion follows, we write the $\ell$-layer output as $f_\ell=N^{-1/2}\sum_ia_i\sigma_p(u_i(x))$, where $u_i=z_{\ell,i}$. For a fixed neuron $i$, $u_i$ is a network with $\ell-1$ hidden layers and a linear readout, described by an NTK $\Theta_{\ell-1}(x,x')$. When we differentiate $f_\ell$ to get the $\ell$-layer NTK, we get two contributions: one from differentiating the readout weights $a_i$, which gives $S_\ell$, and one from differentiating the preactivations $u_i$, which gives $D_\ell\Theta_{\ell-1}$. This leads to the recursion relation
\begin{equation}
    \Theta_\ell=S_\ell+D_\ell\,\Theta_{\ell-1},
    \label{eq:ntk_recursion}
\end{equation}
whose initial condition is $\Theta_0=S_0=x^\top x'/d$. For $\ell=1$ it reproduces Eq.~\eqref{eq:single_layer_ntk}.

Using the recursion relations, we find the $L$-layer NTK for scaled tanh and interpolated ReLU,
\begin{align}
    \Theta_L^{\tanh}(c)&=(L+1)\left[1-2Lp^2+O(p^4)\right]c\nonumber\\
    &\quad+\frac43L(L+1)p^4c^3+O(p^6),
    \label{eq:tanh_ntk}\\
    \Theta_L^{\rm ReLU}(c)&=(L+1)\left[1-Lp+O(p^2)\right]c\nonumber\\
    &\quad+\frac{L(L+1)}8p^2\mathcal H(c)+O(p^3).
    \label{eq:relu_ntk}
\end{align}
These preserve the leading nonlinear structure of the single-layer NTKs, multiplied by $L(L+1)/2$. To see where this factor comes from, note that to leading order the nonlinear part generated in $S_\ell$ at one layer passes linearly through all later layers. The nonlinear part of $S_\ell$ is therefore $\ell$ times that of $S_1$. The nonlinear part of $D_\ell$ multiplies $\Theta_{\ell-1}\simeq\ell c$. Denoting nonlinear parts by $\delta$, Eq.~\eqref{eq:ntk_recursion} gives
\begin{equation}
    \begin{gathered}
    \delta\Theta_\ell=\ell\,\delta S_1+\ell c\,\delta D_1+\delta\Theta_{\ell-1}=\ell\,\delta\Theta_1+\delta\Theta_{\ell-1}\\
    \Rightarrow\quad
    \delta\Theta_L=\frac{L(L+1)}{2}\,\delta\Theta_1.
    \end{gathered}
    \label{eq:deep_nonlinear}
\end{equation}
The linear coefficient follows similarly. At $p=0$, the NTK is simply $\Theta_L=(L+1)c$, since each of the $L+1$ weight matrices contributes $c$. At small $p$, a single layer multiplies the linear part by a factor $\alpha$, which appears both as the linear coefficient of $\mathcal C_p$ and as the constant term of $\mathcal D_p$. It is $\alpha=1-2p^2+O(p^4)$ for scaled tanh and $\alpha=(1-p/2)^2$ for interpolated ReLU, and the recursion gives the linear coefficient $(L+1)\alpha^L$.
The expansions hold as $p\to0$ at fixed depth; when depth varies, small accumulated corrections require approximately $Lp^2\ll1$ for scaled tanh and $Lp\ll1$ for interpolated ReLU.

%%%%%%%%%%%%%%%%%%%%%%%%%%%%%%%%%%%%%%%%%%%%%%%%%%%%%%%%%%%
\section{Two-mode model}\label{sec:two_mode}

\subsection{Eigenmodes of the NTK}\label{sec:eigenmodes}
Given a fixed NTK $\Theta(x,x')$, we define the kernel operator
\begin{equation}
    (\mathcal T\varphi)(x)=\mathbb E_{x'}[\Theta(x,x')\varphi(x')].
    \label{eq:kernel_operator}
\end{equation}
A function $\varphi$ is an \emph{eigenmode} if $\mathcal T\varphi=\lambda\varphi$: applying the kernel changes its size, but not its shape. From the dynamics in Eq.~\eqref{eq:ntk_flow} we see that the error in such a function decays as $e^{-\lambda t}$, so the eigenvalue $\lambda$ is the \emph{learning rate} of the function.

We take the inputs uniformly distributed on the sphere of radius $\sqrt d$, as in Sec.~\ref{subsec:rates}, with $d\ge2$. Rotations then leave both the kernel and the input distribution unchanged, so the learning dynamics commutes with rotations and its eigenmodes are the spherical harmonics.
The learning rate of the degree-$k$ harmonics can be written as a one-dimensional average. Let $U$ be one coordinate of a uniformly distributed point on the \emph{unit} sphere, and choose the reference input $x=\sqrt d\,e_1$. Then $c=x^\top x'/d=U$, while the degree-$k$ harmonic at $x'$ is a polynomial $P_k(U)$ normalized to have value one at the reference input, such as $P_2=(dU^2-1)/(d-1)$ and $P_3=[(d+2)U^3-3U]/(d-1)$.
Evaluating the eigenfunction equation at the reference input gives
\begin{equation}
    \lambda_k=\mathbb E\left[\Theta(U)\,P_k(U)\right],
    \label{eq:funk_hecke}
\end{equation}
which is the Funk--Hecke formula~\cite{atkinson_spherical_2012}. We use the moments $\mathbb E[U^{2n}]=(2n-1)!!/[d(d+2)\cdots(d+2n-2)]$.

\subsection{Learning rates}\label{sec:rates}
We now connect the learning rates $\lambda_1$ and $\lambda_k$ to the two-mode model of the main text. At $p=0$, the NTK is simply $\Theta_L=(L+1)c$, and with $\mathbb E[U^2]=1/d$ the linear-mode rate is $\lambda_1(0)=(L+1)/d$. At small nonzero $p$, it receives corrections,
\begin{equation}
    \begin{gathered}
    \lambda_1^{\tanh}=\frac{L+1}{d}\left[1-2Lp^2+O(p^4)\right],\\
    \lambda_1^{\rm ReLU}=\frac{L+1}{d}\left[1-Lp+O(p^2)\right].
    \end{gathered}
    \label{eq:lambda1}
\end{equation}
The learning rate of the nonlinear mode depends on the specific form of the activation, which we now analyze one by one.

\emph{Scaled tanh:} The first nonlinear term in Eq.~\eqref{eq:tanh_ntk} is cubic, and therefore we choose $k=3$. The term proportional to $c$ does not contribute, since $P_3$ is orthogonal to $U$. The learning rate is
\begin{equation}
    \lambda_3=\frac{8L(L+1)}{d(d+2)(d+4)}p^4+O(p^6)=O(g^2).
    \label{eq:lambda3}
\end{equation}
While the numerical prefactor has a nontrivial form, the dependence on $g$ follows directly from the kernel: its first nonlinear term is $O(g^2)$, and that is what dictates the scaling of the learning rate.

\emph{Interpolated ReLU.} Since the NTK only has even nonlinearities to leading order, we choose $k=2$. The quadratic eigenvalue of $\mathcal H$ is
\begin{equation}
    \begin{split}
    \nu_2&=\mathbb E\left[\mathcal H(U)P_2(U)\right]\\
    &=\frac{6}{\pi d(d+2)}\left[1+\frac{5}{6(d+4)}+\dots\right]>0,
    \end{split}
    \label{eq:nu2}
\end{equation}
where we summed the series~\eqref{eq:H_series} term by term using $\mathbb E[U^{2n}P_2(U)]=2n\,\mathbb E[U^{2n}]/(d+2n)$. Therefore
\begin{equation}
    \lambda_2=\frac{L(L+1)}8\,\nu_2\,p^2+O(p^3)=O(g^2).
    \label{eq:lambda2}
\end{equation}

\subsection{Onset}\label{sec:onset_scaling}
For both scaled tanh and interpolated ReLU, we find that the selected nonlinear learning rate is $O(g^2)$, while the linear learning rate approaches a nonzero constant as $g\to0$. The linear mode is therefore learned parametrically faster than the nonlinear one.

Assuming zero initial output, as in the main text, each mode evolves independently, $a_j(t)=A_j(1-e^{-\lambda_jt})$, which leads to Eq.~\eqref{eq:M_onset_simplified} of the main text. At a fixed budget $t=T$, it gives an onset-like curve as a function of $p$. The recruited nonlinear content is
\begin{equation}
    \frac{a_k(T)}{A_k}=1-e^{-\lambda_kT}\simeq1-\exp\left[-\mu_kTg^2(p)\right],
    \label{eq:recruitment}
\end{equation}
where $\mu_k>0$ is the leading rate coefficient. Recruitment to a fixed fraction of the target occurs when the argument of the exponential is $O(1)$, i.e., when $g^2(p)\sim1/T$. A fixed threshold in $M$ gives the same scaling once the linear mode has relaxed ($\lambda_1T\gg1$), provided it lies below the final value $A_k/\sqrt{A_1^2+A_k^2}$. For $g\propto p^n$, this directly gives
\begin{equation}
    p_*\propto T^{-m},\qquad m=\frac1{2n}=\left(2\,\frac{d\ln g}{d\ln p}\right)^{-1},
    \label{eq:onset_exponent}
\end{equation}
that is, $p_*\propto T^{-1/4}$ for scaled tanh and $p_*\propto T^{-1/2}$ for interpolated ReLU.

\subsection{Test on an engineered target}\label{sec:engineered}
\begin{figure}[t]
    \centering
    \includegraphics[width=3.375in]{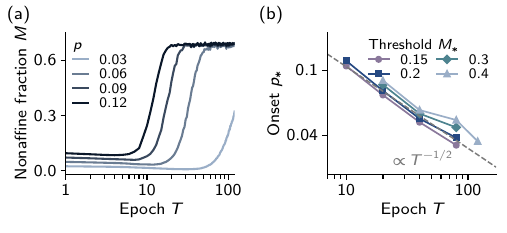}
    \caption{Onset on the engineered target of Eq.~\eqref{eq:engineered} with interpolated ReLU. One hidden layer of width 256, 20 seeds.
    (a)~Median nonaffine fraction $M$ during training, for four values of $p$.
    (b)~Onset $p_*$ at which the median $M$ reaches the threshold $M_*$, for four thresholds. The dashed line is the prediction $p_*\propto T^{-1/2}$.
    The training set contains 40000 inputs, and we measure $M$ on 20000 held-out inputs.
    }
    \label{fig:engineered}
\end{figure}

Equation~\eqref{eq:onset_exponent} was derived for an infinitely wide network with inputs uniformly distributed on the sphere, whereas the networks we train are finite and their data are not uniform. The two-mode model predicts the exponent $m$ for a target whose nonlinear part lies in the leading channel of the activation. To test it, we engineer such a target for interpolated ReLU, and train on the squared loss with the optimizer, batch size, and initialization of Appendix~\ref{sec:examples}, although the derivation assumes gradient flow. The inputs are $x\sim\mathcal N(0,I_d)$ with $d=64$, and the target is
\begin{equation}
    y=z+\frac{z^2-1}{\sqrt2},\qquad z=v^\top x,
    \label{eq:engineered}
\end{equation}
where $v$ is a fixed random unit vector, so that $z$ is a standard Gaussian. The two terms are orthonormal Hermite polynomials of $z$. At large $d$, $x$ concentrates near the sphere of radius $\sqrt d$, where $z^2-1$ is the degree-2 spherical harmonic along $v$: the nonlinear part of the target lies in the quadratic channel of Eq.~\eqref{eq:relu_ntk}, and Eq.~\eqref{eq:onset_exponent} predicts $m=1/2$. 

Figure~\figsref{fig:engineered}{(a)} follows $M$ during training. At each $p$, the network first fits the linear part of the target and $M$ stays small. After a delay that grows as $p$ decreases, $M$ rises to a plateau close to the nonaffine fraction $1/\sqrt2$ of the target itself. Figure~\figsref{fig:engineered}{(b)} shows the resulting onset. We define $p_*(T)$ as the value of $p$ at which the median $M$ across seeds reaches a threshold $M_*$, interpolating linearly in $(\ln p,\ln M)$ between the four simulated values of $p$. Fitting $\ln p_*$ against $\ln T$ gives values of $m$ between $0.43$ and $0.54$, close to the predicted $1/2$.

%%%%%%%%%%%%%%%%%%%%%%%%%%%%%%%%%%%%%%%%%%%%%%%%%%%%%%%%%%%
\section{Nonlinearity below the onset}\label{sec:background}

When $p<p_*$, the nonaffine fraction $M$ is small but nonzero, and it has a weak $p$ dependence; see Fig.~\figref{fig:onset}{c} of the main text. The purpose of this section is to explain this background without relying on the NTK or on the infinite-width limit.

Consider a network with linear activations, $\sigma(z)=z$. After training time $T$, the network learns some weights $\theta_0(T)$ that lead to an affine function $f_{\theta_0(T)}(x)$. This is our reference network. We now consider a network that started from the same initialization and saw the same training set, but was trained with the activation $\sigma_p(z)$ at $p>0$. Compared to the linear network, (i)~the weights $\theta_g(T)$ are different from $\theta_0(T)$, and (ii)~the nonlinear activation $\sigma_p$ must be inserted at the readout of every hidden layer.

The first effect (weight correction) is subleading. To see this, we write $\theta_g(T)=\theta_0(T)+O(g)$. If we just take these updated weights and evaluate the output with the \emph{linear} activation, we still get an affine function, which does not contribute to $M$ at order $g$. The leading-order contribution to $M$ therefore comes from taking the linear weights $\theta_0(T)$ and swapping in the nonlinear activation $\sigma_p$, while keeping the leading $O(g)$ term in the \emph{activation} expansion.

This contribution can be calculated from the linear reference network. To illustrate the idea, consider a network with two hidden layers,
\begin{equation}
    \begin{gathered}
    z_1=W_1x+b_1,\quad h_1=\sigma_p(z_1),\\
    z_2=W_2h_1+b_2,\quad h_2=\sigma_p(z_2),\\
    f=W_3h_2+b_3,
    \end{gathered}
    \label{eq:two_layer_network}
\end{equation}
where $z$'s are preactivations, $h$'s are postactivations, $W$'s are weights, and $b$'s are biases. Using $\sigma_p(z)=z+g\chi(z)+O(g^2)$, we work forward. The first preactivation does not depend on $p$ when the weights are fixed, $z_1^0=W_1x+b_1$, and $h_1=z_1^0+g\chi(z_1^0)+O(g^2)$. The first-layer correction passes through $W_2$,
\begin{equation}
    z_2=z_2^0+gW_2\chi(z_1^0)+O(g^2),\qquad z_2^0=W_2z_1^0+b_2,
    \label{eq:second_preactivation}
\end{equation}
and the second activation and the readout give
\begin{equation}
    \begin{split}
    h_2&=z_2^0+g\left[W_2\chi(z_1^0)+\chi(z_2^0)\right]+O(g^2),\\
    f&=\underbrace{\left(W_3z_2^0+b_3\right)}_{f_{\rm lin}}\\
    &\quad+g\underbrace{\left[W_3W_2\chi(z_1^0)+W_3\chi(z_2^0)\right]}_{\Phi}+O(g^2).
    \end{split}
    \label{eq:second_layer_output}
\end{equation}
We therefore write $f_{\theta,p}=f_{\rm lin}(\theta)+g\Phi(\theta)+O(g^2)$. For the general case of $L$ hidden layers,
\begin{equation}
    \Phi(\theta;x)=\sum_{\ell=1}^LW_{L+1}\cdots W_{\ell+1}\,\chi\bigl(z_\ell^0(x)\bigr),
    \label{eq:Phi}
\end{equation}
where $z_\ell^0$ are the preactivations of the same weights with identity activations.

To evaluate the nonaffine fraction, we notice that $f_{\rm lin}$ is affine regardless of the weights, and thus the projector $\Pi_{\rm aff}^{\perp}=1-\Pi_{\rm aff}$ removes it: $\Pi_{\rm aff}^{\perp}f_{\rm lin}=0$. For the remaining piece of $f$, replacing $\theta_g$ with $\theta_0$ only contributes at $O(g^2)$, and $\Pi_{\rm aff}^{\perp}f_{\theta_g,p}=g\,\Pi_{\rm aff}^{\perp}\Phi(\theta_0)+O(g^2)$. The nonaffine fraction is therefore given by
\begin{equation}
    \begin{split}
    M(T,p)&=g\,\frac{\|\Pi_{\rm aff}^{\perp}\Phi(\theta_0(T))\|}{\|f_{\rm lin}(\theta_0(T))-\mathbb E[f_{\rm lin}(\theta_0(T))]\|}\\
    &\quad+O(g^2).
    \end{split}
    \label{eq:background}
\end{equation}
For a classifier, $f$ and $\Phi$ are the centered logits and the norms are Frobenius norms, as in Eq.~\eqref{eq:M_classifier}.
We therefore see that the leading perturbative correction to $M$ is of order $g$, in agreement with the $p^2$ dependence we find empirically for scaled tanh.

%%%%%%%%%%%%%%%%%%%%%%%%%%%%%%%%%%%%%%%%%%%%%%%%%%%%%%%%%%%

\begin{figure*}[t]
    \centering
    \includegraphics[width=\textwidth]{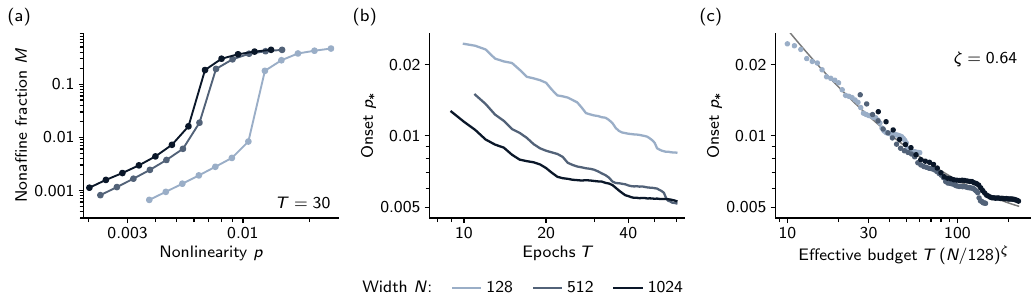}
    \caption{Scaled tanh on KMNIST, trained from initialization at each value of $p$, with two hidden layers of width $N$ and 15 seeds at each point.
    (a)~Median nonaffine fraction $M$ after $T=30$ epochs for different widths.
    (b)~Onset $p_*$, at which the median $M$ reaches 0.1, as a function of the training time $T$.
    (c)~The same onsets as a function of the effective budget $T(N/128)^\zeta$, with $\zeta$ chosen to minimize the scatter about a common curve (gray, quadratic in logarithmic coordinates).}
    \label{fig:width_clock}
\end{figure*}

\section{Comparison with thermodynamic transition}\label{sec:thermo}

The sharp rise of the nonaffine fraction $M$ as the control parameter $p$ increases in Fig.~\ref{fig:onset} resembles a continuous phase transition. Two standard ways to examine such a transition are finite-size scaling and the response to an external field that couples to the order parameter~\cite{chaikin_principles_1995}. Here we apply both to scaled tanh on KMNIST, with the width $N$ of the hidden layers playing the role of the system size.

\subsection{Finite-width scaling}\label{sec:fss}
In a finite thermodynamic system, the transition is rounded, and the value of the control parameter at which the order parameter rises shifts with the system size. As the size grows, the transition sharpens. To test whether the onset behaves in this way, we train networks at widths $N=128$, 512, and 1024. We define the onset $p_*(T)$ as the value of $p$ at which the median $M$ across seeds reaches 0.1 after $T$ epochs, as in Appendix~\ref{sec:engineered}.
The onset shifts to smaller $p$ as the width grows [Fig.~\figref{fig:width_clock}{a}]. However, it does not become sharper, but rather maintains its shape.

Training for longer produces the same shift [Fig.~\figref{fig:width_clock}{b}], which suggests that width and training time play similar roles. If they enter only through a single combination $TN^\zeta$, the curves of $\ln p_*$ against $\ln T$ for different widths are horizontal shifts of one another, by $\zeta\ln N$. Fitting a single shift $\zeta$, with a quadratic master curve in $\ln(TN^\zeta)$, gives $\zeta=0.64$ [Fig.~\figref{fig:width_clock}{c}].
Width therefore acts on the onset as additional training time: doubling the width is worth a factor $2^\zeta\approx1.56$ in the budget. This is unlike the role of size in a thermodynamic transition, where it limits the correlation length and thereby controls how sharp the transition is. We notice that the infinite-width kernel of Appendix~\ref{sec:ntk} does not depend on $N$, so the value of $\zeta$ must come from finite-width training dynamics.

Interpolated ReLU exhibits qualitatively different behavior, with its onset (on KMNIST) moving to \emph{larger} $p$ with width. On the engineered target of Appendix~\ref{sec:engineered}, whose nonlinear part lies in the leading channel of interpolated ReLU, the onset does not move with width. This highlights the range of task- and activation-dependent possible behaviors, which are all distinct from equilibrium phase transitions.

\subsection{Coupling to an external field}\label{sec:field}
A second test of the analogy is to couple a field directly to the nonaffine fraction $M$. In a magnet, the magnetization responds linearly to a weak field $h$ away from the critical point, whereas at the critical point it responds as $h^{1/\delta}$, with $\delta=3$ in mean-field theory~\cite{chaikin_principles_1995}. We couple a field to $M$ by directly adding $-hM$ to the loss. Since $M$ is unsigned, a positive $h$ rewards any nonlinear component of the logits, whether or not it is useful for the task. At each $h$ we train a fresh network from initialization for 30 epochs at fixed $p$, and measure the change $\Delta M(h)=M(h)-M(0)$ for each seed.

\begin{figure}[t]
    \centering
    \includegraphics[width=3.375in]{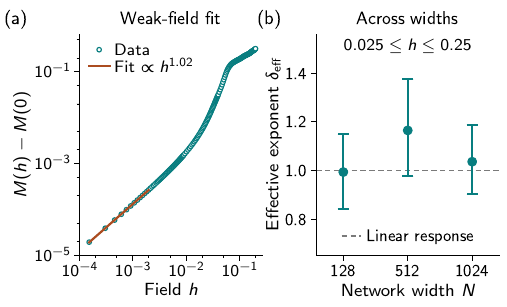}
    \caption{Response of the nonaffine fraction $M$ to a conjugate field $h$. Scaled tanh on KMNIST, trained from initialization for 30 epochs at fixed $p$, with the term $-hM$ added to the loss.
    (a)~Change in $M$ for a single seed at $N=128$  close to the onset. The line is a power-law fit for $h\le0.002$.
    (b)~Effective exponent of the seed-averaged response, $\Delta M\propto h^{1/\delta_{\rm eff}}$, fitted for $0.025\le h\le0.25$ at the onset of each width (12 seeds at $N=128$ and 15 at $N=512$ and 1024). Error bars are 95\% intervals from resampling whole seed curves. The dashed line marks linear response; the mean-field critical response has $\delta=3$.}
    \label{fig:field}
\end{figure}

A dense scan of $h$ close to the onset at width $N=128$ reveals three regimes [Fig.~\figref{fig:field}{a}].
At weak fields, the response is linear, and a fit gives $\Delta M\propto h^{1.02}$.
At intermediate fields the response steepens to $\Delta M\propto h^{2.6}$, as the field brings the learning of the nonlinear feature within the training budget.
At the strongest fields it becomes sublinear, $\Delta M\propto h^{0.70}$.
$M$ changes continuously throughout, with no jump between distinct states, but no single power law describes the whole range.
The effective exponent $\delta_{\rm eff}$ at the lowest fields shows no trend with width [Fig.~\figref{fig:field}{b}].

Any finite system responds linearly to a weak enough field. Near a critical point, however, a window of critical response, $\Delta M\propto h^{1/\delta}$ with $\delta>1$, would open up and widen as the system grows. We find no such window up to $N=1024$. Our widths and budgets are finite, so these data cannot exclude an asymptotic critical exponent, but they give no evidence for one. This test treats $M$ as the order parameter, although it is only one of several possible measures of nonlinearity (Sec.~\ref{sec:onset}), and training for a finite budget does not equilibrate in a free energy to which a field could be conjugate. The field response therefore probes $M$ alone, and it leaves open critical behavior in some other quantity. To summarize this section, the onset is continuous in both $p$ and $h$, as in a continuous transition. However, width acts on it like training time rather than like system size, and neither width nor field reveals the scaling of a critical point.

%%%%%%%%%%%%%%%%%%%%%%%%%%%%%%%%%%%%%%%%%%%%%%%%%%%%%%%%%%%
\section{Rescaling scaled tanh}\label{sec:rescaling}
In Sec.~\ref{sec:hysteresis-phenomenology}, we used a rescaling of the parameters that maps scaled tanh at any $p>0$ onto plain tanh to rule out a $p$-dependent minimum of the loss as the origin of the hysteresis. Here we derive this map and examine its effect on training, which, unlike the loss landscape, does not stay invariant under it.

For a single neuron, scaled tanh is plain tanh with rescaled parameters,
\begin{equation}
    \begin{split}
    a\,\sigma_p(wx+b)&=a\,\frac{\tanh\bigl(p(wx+b)\bigr)}{p}\\
    &=\frac ap\,\tanh\bigl((pw)x+pb\bigr).
    \end{split}
    \label{eq:tanh_rescaling}
\end{equation}
In a network with $L$ hidden layers, written as in Eq.~\eqref{eq:two_layer_network}, the corresponding map is
\begin{equation}
    \begin{gathered}
    W_1\to pW_1,\qquad b_\ell\to p\,b_\ell\ \ (\ell\le L),\\
    W_\ell\to W_\ell\ \ (2\le\ell\le L),\\
    W_{L+1}\to\frac{W_{L+1}}{p},\qquad b_{L+1}\to b_{L+1}.
    \end{gathered}
    \label{eq:rescaling_map}
\end{equation}
Here primes denote the plain-tanh network, $z_1'=pz_1$ and $h_1'=ph_1$; if $h_{\ell-1}'=ph_{\ell-1}$, then $z_\ell'=W_\ell(ph_{\ell-1})+pb_\ell=pz_\ell$ and $h_\ell'=ph_\ell$. The output weights cancel the last factor of $p$, so the two networks make the same prediction on every input. The same holds for any activation of the form $\sigma(pz)/p$, such as scaled sine.

We write the map as $\theta'=S_p\theta$, where $S_p$ is diagonal with entries $p$, 1, and $1/p$. Since the loss depends on the parameters only through the predictions, $\mathcal L_p(\theta)=\mathcal L_1(S_p\theta)$, and the chain rule gives
\begin{equation}
    \begin{gathered}
    \nabla\mathcal L_p(\theta)=S_p\nabla\mathcal L_1(S_p\theta),\\
    \nabla^2\mathcal L_p(\theta)=S_p\,\nabla^2\mathcal L_1(S_p\theta)\,S_p.
    \end{gathered}
    \label{eq:rescaling_hessian}
\end{equation}
For $p>0$, $S_p$ is invertible, so the gradients vanish together and the Hessians have the same signature. Minima, saddles, and the barriers between them are thus mapped onto those at $p=1$, and all $p>0$ have equivalent unregularized loss landscapes. An onset or a hysteresis loop at $p>0$ therefore cannot come from a minimum that appears or disappears.

The map does not preserve training, however. First, we draw the initial weights from a $p$-independent distribution (Appendix~\ref{sec:examples}), so in plain-tanh coordinates every hidden preactivation starts $p$ times smaller. Sweeping $p$ at a fixed initialization is thus equivalent to sweeping the initialization scale of a plain-tanh network, which is known to control whether a network learns features or stays close to its linearization~\cite{chizat_lazy_2019}. Second, the optimizer is not invariant. With $\theta_i'=s_i\theta_i$, the first of Eqs.~\eqref{eq:rescaling_hessian} turns a gradient-descent step with learning rate $\eta$ into
\begin{equation}
    \Delta\theta_i'=s_i\Delta\theta_i=-\eta s_i^2\,\frac{\partial\mathcal L_1}{\partial\theta_i'},
    \label{eq:gd_rescaling}
\end{equation}
which is gradient descent on plain tanh with learning rate $\eta s_i^2$ for parameter $i$. For Adam, the learning rate becomes $\eta s_i$ and the constant $\epsilon$ becomes $\epsilon/s_i$. Compared with ordinary Adam on plain tanh, the first-layer weights and hidden biases of scaled tanh therefore learn with a learning rate smaller by a factor of $p$, and the output weights with one larger by a factor of $1/p$.

\begin{figure}[t]
    \centering
    \includegraphics[width=3.375in]{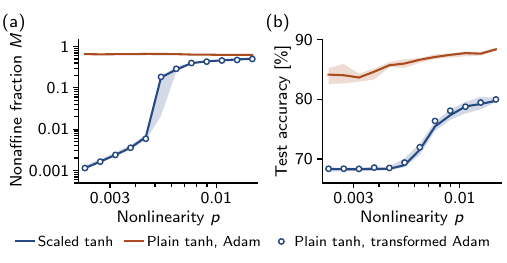}
    \caption{The rescaled network learns on a different clock. KMNIST, two hidden layers of width 512, 60 epochs from initialization. Each scaled-tanh network (blue) is mapped by Eq.~\eqref{eq:rescaling_map} to a plain-tanh network that computes the same function, which is then trained with ordinary Adam (orange) or with Adam transformed as in the text (circles). Lines show medians over 15 seeds and shading the interquartile range; circles show medians.
    (a)~Nonaffine fraction $M$.
    (b)~Test accuracy.}
    \label{fig:rescaling_control}
\end{figure}

\begin{figure*}[t]
    \centering
    \includegraphics[width=\textwidth]{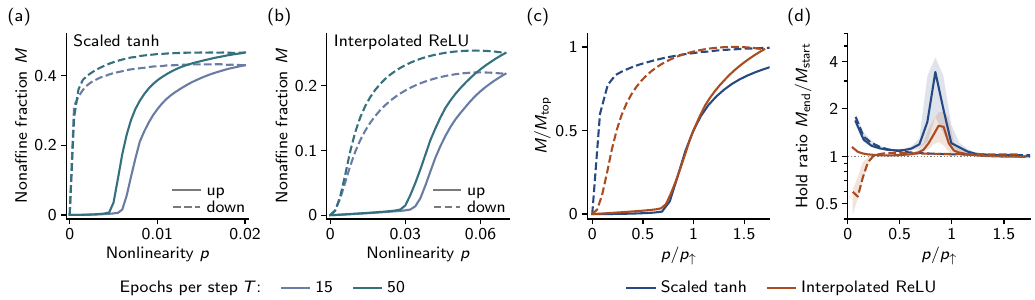}
    \caption{Hysteresis loops of the nonaffine fraction $M$ for the two activations. KMNIST, two hidden layers of width 128, with $T$ epochs at each value of $p$ (30 seeds at $T=15$ and 60 at $T=50$). Solid and dashed lines denote increasing and decreasing $p$.
    (a)~Scaled tanh, in steps of $\Delta p=0.0005$.
    (b)~Interpolated ReLU, in steps of $\Delta p=0.002$.
    (c)~The loops at $T=50$, with $p$ rescaled by $p_\uparrow$ and $M$ by $M_{\rm top}$.
    (d)~Ratio between $M$ after the $T=50$ epochs of training at each value of $p$ and $M$ immediately after $p$ is changed. Lines show medians over seeds, shading the interquartile range, and the dotted line marks no change.}
    \label{fig:loops_activations}
\end{figure*}

To measure the effect of these differences, we map each scaled-tanh initialization to plain tanh and train both networks with the same seeds and minibatches (Fig.~\ref{fig:rescaling_control}). Trained with ordinary Adam, the plain-tanh networks show no onset at all, and their test accuracy is higher than that of scaled tanh throughout. Trained with the transformed Adam, they reproduce the scaled-tanh results at every $p$. Networks that start from the same function on the same loss landscape can therefore learn on very different clocks.

%%%%%%%%%%%%%%%%%%%%%%%%%%%%%%%%%%%%%%%%%%%%%%%%%%%%%%%%%%%
\section{Further hysteresis scans}\label{sec:hysteresis}

Figure~\ref{fig:hysteresis} of the main text shows the hysteresis loops of scaled tanh at width 128, for five values of the number of epochs $T$ spent at each value of $p$. Here we address additional details on how the loops depend on the activation, width, and step size $\Delta p$. All sweeps follow the protocol of the main text: the weights are carried from one value of $p$ to the next, and the optimizer is reset at each value. 

\subsection{Activation dependence}\label{sec:loops_activations}
Scaled tanh and interpolated ReLU both show hysteresis loops [Fig.~\figsref{fig:loops_activations}{(a,b)}]. To compare the two loops, we rescale each by its own $p_\uparrow$ and $M_{\rm top}$ [Fig.~\figref{fig:loops_activations}{c}]. The upsweeps then nearly coincide up to the onset. The downsweeps do not, with scaled tanh keeping the learned feature much further below its onset.

The difference between the return branches can be traced to what training does at each value of $p$. We measure $M$ immediately after $p$ is changed, with the weights fixed, and again after the $T$ epochs of training at the new $p$ [Fig.~\figref{fig:loops_activations}{d}]. On both upsweeps, training increases $M$, most strongly just below $p_\uparrow$, where the network learns the nonlinear feature within a single step. On the downsweeps, the two activations part ways. For scaled tanh, decreasing $p$ lowers $M$ at fixed weights, and training then rebuilds part of it. For interpolated ReLU, below $0.15\,p_\uparrow$, training instead reduces $M$, so its down branch relaxes toward its up branch. This contrast is consistent with the role of hidden scale. Rescaling the incoming weights of a neuron by $r$ and its outgoing weights by $1/r$ multiplies the cubic correction of scaled tanh by $r^2$, but leaves interpolated ReLU unchanged. A network can therefore preserve the nonlinearity of scaled tanh as $p$ decreases by growing its hidden scale, a route that hidden scale alone does not offer to interpolated ReLU.

\begin{figure*}[t]
    \centering
    \includegraphics[width=\textwidth]{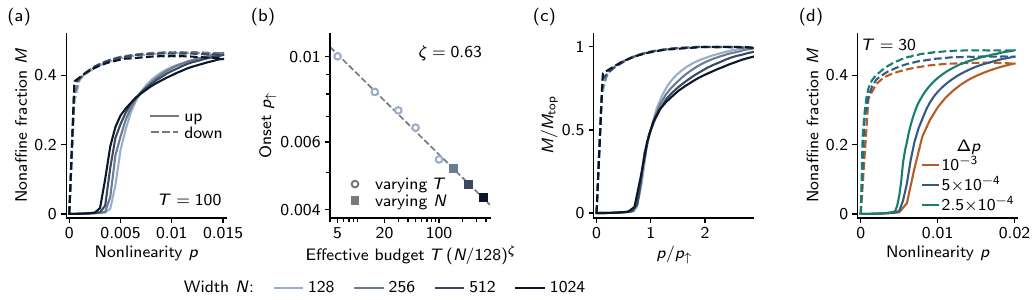}
    \caption{Hysteresis loops of the nonaffine fraction $M$ for scaled tanh at different widths and step sizes. KMNIST, two hidden layers. Solid and dashed lines denote increasing and decreasing $p$.
    (a)~Loops with $T=100$ epochs at each value of $p$, in steps of $\Delta p=0.0005$, for widths $N=128$ to 1024 (25 seeds each).
    (b)~Upsweep onset $p_\uparrow$ for these four widths (squares) and for the five values of $T$ of Fig.~\ref{fig:hysteresis} at $N=128$ (open circles), as a function of the effective budget $T(N/128)^\zeta$. The value of $\zeta$ and the dashed line come from a joint power-law fit to all eight sweeps.
    (c)~The loops of (a), with $p$ rescaled by $p_\uparrow$ and $M$ by $M_{\rm top}$.
    (d)~Loops at width $N=128$ with $T=30$ epochs at each value of $p$, for three step sizes $\Delta p$ (30 seeds each).}
    \label{fig:loops_widths}
\end{figure*}

\subsection{Width dependence}\label{sec:loops_widths}
We now sweep scaled tanh at widths $N=128$, 256, 512, and 1024, with $T=100$ and 25 seeds each, up to $p=0.015$ [Fig.~\figref{fig:loops_widths}{a}]. As for the networks trained from initialization in Appendix~\ref{sec:fss}, the main effect of width is to move the upsweep to smaller $p$, while $M_{\rm top}$ changes by less than 3\%.

This raises the question of whether width again acts as training time. The five values of $T$ of Fig.~\ref{fig:hysteresis} at $N=128$, together with the four widths at $T=100$, give eight sweeps. A joint fit $\ln p_\uparrow=c_0+c_1\ln T+c_2\ln N$ gives $c_1=-0.20$ and $c_2=-0.126$. All eight sweeps therefore lie on a single curve as a function of $TN^\zeta$, with $\zeta=c_2/c_1=0.63$, in agreement with $\zeta=0.64$, which we found independently for networks trained from initialization (Appendix~\ref{sec:fss}).
We also notice that, when rescaled by $p_\uparrow$ and $M_{\rm top}$, the loops of the four widths nearly collapse [Fig.~\figref{fig:loops_widths}{c}]. A wider network thus traces essentially the same loop, shifted to smaller $p$.

\subsection{Step size dependence}\label{sec:loops_step_size}
Figure~\figref{fig:loops_widths}{d} compares three step sizes $\Delta p$ for scaled tanh at width $N=128$, with $T=30$ epochs at each value of $p$. At fixed $T$, a smaller step slows the sweep, since the network now trains for $T/\Delta p$ epochs per unit of $p$. In the model of the main text, the sweep enters only through this rate, $v=\Delta p/T$, so halving $\Delta p$ should act like doubling $T$ and give $p_\uparrow\propto\Delta p^{1/5}$. Indeed, the upsweep onset moves to smaller $p$ as $\Delta p$ decreases, with an effective exponent of about 0.17 between the largest and smallest steps. The loop therefore depends on the step size through the sweep rate, and does not converge as $\Delta p\to0$ at fixed $T$.

%%%%%%%%%%%%%%%%%%%%%%%%%%%%%%%%%%%%%%%%%%%%%%%%%%%%%%%%%%%
\section{Hysteresis without bistability}\label{sec:branches}
In the main text, we attributed the hysteresis to slowly trained weights rather than to two stable states (Secs.~\ref{sec:hysteresis-phenomenology} and~\ref{sec:hysteresis-origin}). In this appendix we test this picture on the trained networks themselves, by training each branch further at fixed $p$ and by following the downsweep to the smallest values of $p$.

At the same $p$, the upsweep network is still nearly linear, while the downsweep network retains a nonlinear feature learned at larger $p$. We call the latter state \emph{recruited}. In thermodynamic systems, hysteresis of this kind usually signals bistability, i.e., two stationary states, each stable under the dynamics and separated by a barrier~\cite{chaikin_principles_1995}. The rescaling of Appendix~\ref{sec:rescaling} excludes a $p$-dependent minimum of the loss for scaled tanh, but as we saw there, training at a finite budget does not simply follow the loss landscape. Here we test bistability directly, without relying on the rescaling. If the two branches were stable states, a network in either of them would stay there when trained further at fixed $p$. We find that the nearly linear state does not stay: training moves it toward the recruited state, at a rate that decreases smoothly as $p$ decreases. All results in this section are for scaled tanh on KMNIST, with two hidden layers.

Two groups of networks already appear without any sweep, in the distribution of $M$ across seeds trained from initialization at fixed $p$ near the onset [Fig.~\figref{fig:branches}{a}]. At width 512 and $T=30$, each seed either remains near the background of Appendix~\ref{sec:background} or has learned the nonlinear feature. A histogram with two groups whose weights shift with the control parameter is a signature of coexistence at a first-order transition.

Two observations show that the groups are not two stable states. First, the region between them is sparse but not empty; these are networks caught in transit. Second, the lower group empties with further training. Apart from brief recrossings of the threshold, no seed returns to the lower group. Each seed therefore learns the feature at its own time, and the histogram at a fixed budget captures this spread of times at a single moment. The times depend on $p$ through an approximate clock. Writing the time at which seed $s$ crosses the threshold as $t_s(p)\propto p^{-a}$, we find $a=2.05$~\footnote{The NTK rate $\lambda_3\propto g^2$ [Eq.~\eqref{eq:rates_main}] would give $t\propto p^{-4}$, but this prediction need not apply in the finite-width regime.}. With $a\approx2$ fitted on a separate set of seeds, the crossing time of a seed at the smallest $p$ reliably predicts its crossing times at the other values of $p$.

Further below the onset, learning the feature takes longer, so we follow networks trained from initialization at width 512 for 3000 epochs (10 seeds at each $p$). For the larger values of $p$, all seeds eventually cross $M=0.1$. At the smallest values of $p$, no seed crosses within 3000 epochs, but $M$ keeps growing throughout. In contrast, networks prepared in the recruited state by 100 epochs of training at $p=0.015$, and brought to the same $p$ with the rescaling of Appendix~\ref{sec:rescaling} so that their function is unchanged, stay recruited over the same 3000 epochs. At these values of $p$, the networks therefore retain the memory of their preparation. This shows that the nearly linear state is not stationary: at every $p$ we sampled, training moves it toward the recruited state.

The same holds during a sweep. As shown in Appendix~\ref{sec:loops_activations}, for scaled tanh at width 128 and $T=50$, training increases $M$ at every step with $p\le0.006$, on both branches [Fig.~\figref{fig:loops_activations}{d}]. On the upsweep, these values of $p$ lie below the onset, yet $M$ grows during each step. Neither branch is at a stationary state, and both move in the same direction, toward larger $M$.

\begin{figure}[t]
    \centering
    \includegraphics[width=3.375in]{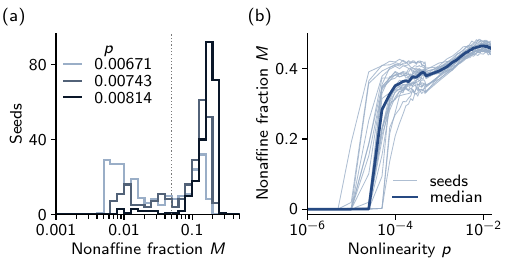}
    \caption{Learning the nonlinear feature near the onset, and losing it near $p=0$. Scaled tanh on KMNIST, two hidden layers of width 512.
    (a)~Distribution of the nonaffine fraction $M$ across 250 seeds trained from initialization for 30 epochs, at three values of $p$ near the onset. The dotted line marks the threshold $M=0.05$ between the two groups.
    (b)~Downsweep with $T=100$ epochs at each value of $p$ (25 seeds), continued on a finer grid below $p=0.0005$. Thin lines show individual seeds and the thick line their median.}
    \label{fig:branches}
\end{figure}

We now examine the small-$p$ regime on a finer grid [Fig.~\figref{fig:branches}{b}]. Every seed loses the nonlinear feature at a positive $p$: the crossings of $M=0.1$ lie between $p=7.5\times10^{-5}$ and $5\times10^{-6}$. This happens during training, not only through the immediate effect of decreasing $p$. At $p=7.5\times10^{-5}$, training still increases $M$ in all 25 seeds, but at $2.5\times10^{-5}$ it decreases $M$ in 18 of them, while the training loss decreases in all 25. Within this protocol, the down branch therefore ends at a small but positive $p$.
Taken together, these measurements describe a single slow flow observed at different stages, rather than two stable states.

%%%%%%%%%%%%%%%%%%%%%%%%%%%%%%%%%%%%%%%%%%%%%%%%%%%%%%%%%%%
\section{A solvable model of the hysteresis}\label{sec:sweep_model}

The measurements of Appendix~\ref{sec:branches} point to a single slow flow with a long-lived memory, rather than to two stable states. In this section we give the details of the simple model of the main text, in which such a memory can be followed exactly. Its loss has a single minimum at every $p>0$, so any memory it shows must come from the training dynamics.

\subsection{The model}\label{sec:sweep_model_def}

We take the two-mode target of Appendix~\ref{sec:two_mode}, $y(x)=A_1\varphi_1(x)+A_k\varphi_k(x)$, with $A_k>0$. Here $\varphi_k$ need not be an eigenmode of the NTK: it can be any fixed nonlinear pattern, normalized and orthogonal to every affine function,
\begin{equation}
    \mathbb E[\varphi_k^2]=1,\qquad \mathbb E[\varphi_k]=0,\qquad \mathbb E[x\,\varphi_k]=0.
    \label{eq:sweep_pattern}
\end{equation}
The prediction is $f(x)=A_1\varphi_1(x)+a_k\,\varphi_k(x)$, with $a_k=p^nw$, assuming the linear part is already fitted. The only trainable parameter is $w$, which sets how strongly the pattern is expressed. The prediction error is then $f-y=(a_k-A_k)\varphi_k$, and by Eq.~\eqref{eq:sweep_pattern} the loss is
\begin{equation}
    \mathcal L=\frac12\mathbb E\left[(f-y)^2\right]=\frac12\left(A_k-p^nw\right)^2.
    \label{eq:sweep_loss}
\end{equation}
At every $p>0$, the loss has a single minimum, at $w_*=A_k/p^n$, where $a_k=A_k$. A dependence on history in this model therefore cannot come from two stable states. It must come from the time $w$ needs to approach $w_*$, while $w_*$ itself moves with $p$.

\subsection{Training during a sweep}\label{sec:sweep_model_dynamics}

Under gradient flow with learning rate $\eta$, the dynamics is $\dot w=\eta p^n(A_k-a_k)$. When $p$ changes in time, the chain rule gives Eq.~\eqref{eq:db_dt} of the main text,
\begin{equation*}
    \dot a_k=n\frac{\dot p}{p}\,a_k+\eta p^{2n}(A_k-a_k).
\end{equation*}
The first term changes $a_k$ at fixed $w$: it is the immediate change of the output when $p$ changes, before any training. The second term is training, which drives $a_k$ toward $A_k$ at the rate $\eta p^{2n}$. At fixed $p$ only the second term remains, and starting from $w=0$ it gives $a_k(T)/A_k=1-\exp(-\eta p^{2n}T)$. This is Eq.~\eqref{eq:recruitment} with $\mu_k=\eta$, so a network trained from initialization at fixed $p$ has the onset $p_*\propto T^{-1/(2n)}$ of Eq.~\eqref{eq:onset_exponent}.

We now assume that $p$ changes in steps of $\Delta p$ and train for $T$ epochs at each value, carrying the weights from one value to the next. In the model, this protocol consists of two operations: changing $p$ from $p_{j-1}$ to $p_j$ takes no training time, so $w$ is unchanged and $a_k$ is multiplied by $(p_j/p_{j-1})^n$; training at fixed $p_j$ for a time $T$ relaxes $a_k$ toward $A_k$. Together,
\begin{equation}
    a_{k,j}=A_k+\left[\left(\frac{p_j}{p_{j-1}}\right)^na_{k,j-1}-A_k\right]e^{-\eta p_j^{2n}T}.
    \label{eq:sweep_steps}
\end{equation}
When $|\Delta p|\ll p_j$ and $\eta p_j^{2n}T\ll1$, we can expand both factors to first order. Dividing $a_{k,j}-a_{k,j-1}$ by $T$ then recovers Eq.~\eqref{eq:db_dt} with $\dot p=\pm v$ and $v=|\Delta p|/T$. The stepwise protocol is then approximated by a continuous sweep.

\subsection{Rescaling and the upsweep onset}\label{sec:sweep_model_onset}

For a continuous sweep with $\dot p=\pm v$, time derivatives become $\pm v\,d/dp$. As in the main text, we measure $p$ in units of $p_0=(v/\eta)^{1/(2n+1)}$ and the coefficient in units of the target, $\xi=p/p_0$ and $h=a_k/A_k$. Equation~\eqref{eq:db_dt} becomes
\begin{equation}
    \frac{dh}{d\xi}=\frac n\xi\,h\pm\xi^{2n}(1-h),
    \label{eq:sweep_rescaled}
\end{equation}
with the upper sign on the upsweep and the lower sign on the downsweep. The sweep speed drops out because the training term carries the factor $\eta p_0^{2n+1}/v$, which equals one by the choice of $p_0$. The first term carries no such factor, since the change of $a_k$ at fixed $w$ depends only on the relative change of $p$ and not on how fast it occurs.
The stepwise update~\eqref{eq:sweep_steps} can be written in the same variables, and Fig.~\figref{fig:sweep_model}{a} shows that the two protocols yield very similar results.

Equation~\eqref{eq:sweep_rescaled} contains no parameter other than $n$. Starting from $h=0$, the upsweep is therefore a single curve $h_\uparrow(\xi)$, any threshold on it is crossed at a fixed $\xi_\uparrow$, and $p_\uparrow=\xi_\uparrow p_0\propto(|\Delta p|/\eta T)^{1/(2n+1)}$.
The exponent $1/(2n+1)$ differs from the $1/(2n)$ of training from initialization, and the difference comes from the training accumulated along the sweep. While $a_k\ll A_k$, the readout grows at the rate $\dot w\approx\eta p^nA_k$, which does not depend on $w$. A network that reaches $p$ on the upsweep has been trained at every smaller value $p'$, for a time $dp'/v$ at each, so
\begin{equation}
    \begin{gathered}
    w(p)\approx\frac{\eta A_k}{v}\int_0^pp'^n\,dp'=\frac{\eta A_k\,p^{n+1}}{(n+1)v},\\
    \frac{a_k}{A_k}\approx\frac{\eta p^{2n+1}}{(n+1)v}=\frac{\xi^{2n+1}}{n+1}.
    \end{gathered}
    \label{eq:sweep_accumulated}
\end{equation}
Setting $a_k/A_k$ to be of order one gives again $p_\uparrow\propto(v/\eta)^{1/(2n+1)}$. Comparing with $a_k/A_k\approx\eta p^{2n}T$ for a network trained from initialization at fixed $p$, the sweep acts as an effective training time $p/[(n+1)v]$, which itself grows with $p$. This additional factor of $p$ changes the exponent from $1/(2n)$ to $1/(2n+1)$: the onset on the upsweep carries the memory of all the earlier steps.

\subsection{The two branches}\label{sec:sweep_model_branches}

\begin{figure}[t]
    \centering
    \includegraphics[width=3.375in]{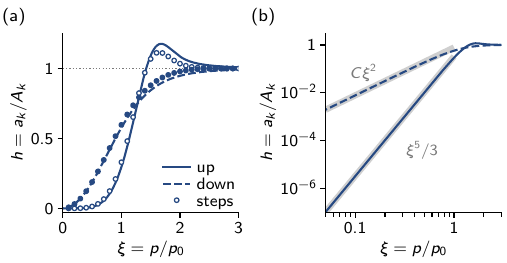}
    \caption{The readout model swept up and down, for $n=2$ as in scaled tanh. The variables are rescaled as in Eq.~\eqref{eq:sweep_rescaled}, and the sweep turns at $\Xi=3$.
    (a)~Rescaled coefficient $h=a_k/A_k$ along continuous upsweeps (solid) and downsweeps (dashed), Eqs.~\eqref{eq:sweep_up} and \eqref{eq:sweep_down}. Circles show the stepwise protocol of Eq.~\eqref{eq:sweep_steps} with $\Delta\xi=0.1$ (open, up; filled, down), and the dotted line marks the target, $h=1$.
    (b)~The same continuous branches on logarithmic axes. Gray lines show their small-$\xi$ forms, $\xi^5/3$ and $C\xi^2$, with $C$ from Eq.~\eqref{eq:sweep_C}.}
    \label{fig:sweep_model}
\end{figure}

To solve Eq.~\eqref{eq:sweep_rescaled} exactly, we follow the rescaled readout $q=h/\xi^n=p_0^nw/A_k$. The first term of Eq.~\eqref{eq:sweep_rescaled} then cancels, since it only describes the change of $a_k$ at fixed $w$, and we are left with the rescaled equation for $\dot w$,
\begin{equation}
    \frac{dq}{d\xi}=\pm\xi^n\left(1-\xi^nq\right).
    \label{eq:sweep_q}
\end{equation}
This equation is linear in $q$. With $\Lambda(\xi)=\int_0^\xi s^{2n}ds=\xi^{2n+1}/(2n+1)$, the training accumulated between $0$ and $\xi$, it becomes $d(qe^{\pm\Lambda})/d\xi=\pm\xi^ne^{\pm\Lambda}$. On the upsweep, we start from $q=0$ at $\xi=0$ and obtain
\begin{equation}
    h_\uparrow(\xi)=\xi^ne^{-\Lambda(\xi)}\int_0^\xi s^ne^{\Lambda(s)}ds.
    \label{eq:sweep_up}
\end{equation}
The downsweep starts at the turning point $\Xi=p_{\max}/p_0$. The readout is carried over, so $q$ is continuous there, and integrating from $\xi$ to $\Xi$ gives
\begin{equation}
    h_\downarrow(\xi)=\xi^ne^{\Lambda(\xi)}\left[\frac{h_\uparrow(\Xi)}{\Xi^n}e^{-\Lambda(\Xi)}+\int_\xi^\Xi s^ne^{-\Lambda(s)}ds\right].
    \label{eq:sweep_down}
\end{equation}
The first term in the brackets is the readout inherited from the turning point, and the integral adds the training during the downsweep. Figure~\figref{fig:sweep_model}{a} shows both branches for $n=2$.

The turning point enters Eq.~\eqref{eq:sweep_down} only through terms proportional to $e^{\Lambda(\xi)-\Lambda(\Xi)}$, which matter only in a short interval below the turning point. The downsweep retains no information about where it turned, beyond the fact that the pattern was learned there, and
\begin{equation}
    h_\downarrow(\xi) \approx \xi^ne^{\Lambda(\xi)}\int_\xi^\infty s^ne^{-\Lambda(s)}ds.
    \label{eq:sweep_down_limit}
\end{equation}
Both branches are then fixed functions of $\xi$, the same for every sweep speed. Since $p_\uparrow\propto p_0$, rescaling $p$ by $p_\uparrow$ maps the loops of all budgets onto a single curve, as in Fig.~\figref{fig:hysteresis}{d}.

Close to $p=0$, the two branches behave very differently, and this is where the memory is most visible [Fig.~\figref{fig:sweep_model}{b}]. When $\xi\ll1$, the whole integration interval in Eq.~\eqref{eq:sweep_up} is small, so we can set $e^{\pm\Lambda}\approx1$ and find $h_\uparrow\approx\xi^{2n+1}/(n+1)$, the accumulated training of Eq.~\eqref{eq:sweep_accumulated}. In Eq.~\eqref{eq:sweep_down}, only the lower limit of the integral is small, so the same approximation does not hold over the whole interval. Instead, we split the integral as $\int_\xi^\Xi=\int_0^\Xi-\int_0^\xi$. The first part does not depend on $\xi$, and the second is $\xi^{n+1}/(n+1)$ to leading order, so the brackets approach the constant
\begin{equation}
    \begin{split}
    C&=\frac{h_\uparrow(\Xi)}{\Xi^n}e^{-\Lambda(\Xi)}+\int_0^\Xi s^ne^{-\Lambda(s)}ds\\
    &\xrightarrow{\Xi\to\infty}\;(2n+1)^{-\frac n{2n+1}}\,\Gamma\!\left(\frac{n+1}{2n+1}\right).
    \end{split}
    \label{eq:sweep_C}
\end{equation}
Hence $h_\downarrow\approx C\xi^n$, and the ratio between the two branches grows without bound as $p\to0$:
\begin{equation}
    \frac{h_\downarrow}{h_\uparrow}\approx C(n+1)\,\xi^{-(n+1)}.
    \label{eq:sweep_ratio}
\end{equation}

The condition $\xi\ll1$ is equivalent to $\eta p^{2n+1}/v\ll1$, i.e., the time $p/v$ that the downsweep needs to go from $p$ to zero is short compared with the learning time $1/(\eta p^{2n})$ at $p$. Below $\xi\sim1$, the readout therefore hardly changes on the way down, and $a_k=p^nw$ decreases only because the amplitude $p^n$ does. To keep $a_k=A_k$, the readout would have to follow $w_*=A_k/p^n$, which diverges as $p\to0$, and training at a vanishing rate cannot keep up. Both branches therefore reach $a_k=0$ at $p=0$, and the loop closes continuously, without any minimum of the loss disappearing.

\subsection{Limitations of the model}\label{sec:sweep_model_limits}

The model reproduces the budget dependence of the upsweep and the collapse of the loops, but its loop differs from the measured ones in two ways.
First, its upsweep overshoots the target. At large $\xi$, training keeps $a_k$ close to $A_k$, but the optimal readout $w_*=A_k/p^n$ moves as $p$ changes, and $w$ lags behind it. The relative lag is the rate $nv/p$ at which $w_*$ moves, divided by the relaxation rate $\eta p^{2n}$, which is $n/\xi^{2n+1}$. On the upsweep $w_*$ decreases, so $w$ remains too large, while on the downsweep it remains too small. Therefore
\begin{equation}
    h_{\uparrow,\downarrow}\approx1\pm\frac n{\xi^{2n+1}},\qquad\xi\gg1.
    \label{eq:sweep_lag}
\end{equation}
The upsweep thus lies above the downsweep at large $\xi$ [Fig.~\figref{fig:sweep_model}{a}], whereas in our measured loops it approaches the downsweep from below [Figs.~\ref{fig:hysteresis} and \ref{fig:loops_activations}].
Second, the loop of the model is much narrower than the measured loops. With the convention of Fig.~\ref{fig:hysteresis}, its downsweep falls to half height at $p_\downarrow=0.86\,p_\uparrow$ for $n=2$ and at $0.63\,p_\uparrow$ for $n=1$, so it also orders the two activations the other way around [Fig.~\figref{fig:loops_activations}{c}]. The model shows how a loop can arise without bistability, but not why the learned feature persists so far below the onset.

\begin{figure*}[t]
    \centering
    \includegraphics[width=\textwidth]{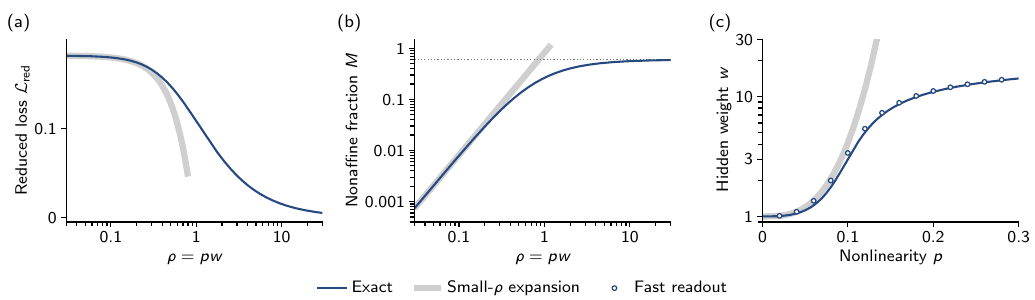}
    \caption{The single scaled-tanh neuron of Fig.~\ref{fig:hidden_memory}, fitting $\mathrm{sign}(x)$ for standard Gaussian $x$.
    (a)~Reduced loss after optimizing the readout, Eq.~\eqref{eq:neuron_V}, as a function of $\rho=pw$. The gray line is the small-$\rho$ expansion, Eq.~\eqref{eq:neuron_small}.
    (b)~Nonaffine fraction $M$ of the neuron, Eq.~\eqref{eq:neuron_M}. The gray line is $\sqrt{2/3}\,\rho^2$, and the dotted line marks the nonaffine fraction of the target, $\sqrt{1-2/\pi}$.
    (c)~Hidden weight on the upsweep of Fig.~\ref{fig:hidden_memory}, from the gradient flow of both weights (line) and from the fast-readout reduction, Eq.~\eqref{eq:neuron_flow} (circles). The gray line is the small-$\rho$ growth, Eq.~\eqref{eq:neuron_growth}.}
    \label{fig:neuron_model}
\end{figure*}

%%%%%%%%%%%%%%%%%%%%%%%%%%%%%%%%%%%%%%%%%%%%%%%%%%%%%%%%%%%
\section{Hysteresis in a single scaled-tanh neuron}\label{sec:neuron_model}

In the readout model of Appendix~\ref{sec:sweep_model}, nothing but training limits the nonlinear coefficient $a_k$, and changing $p$ at fixed readout pushes it past the target (Appendix~\ref{sec:sweep_model_limits}).
In a network, the nonlinearity of the prediction is also limited by the shape of the activation. The single scaled-tanh neuron of the main text is the simplest model with this property. Its memory is stored in the hidden weight rather than in the readout, and its branches are ordered, as in our measured loops. In this section we show how the model is solved and why its branches are ordered.

\subsection{The model}\label{sec:neuron_def}

The input $x$ is a standard Gaussian, the target is $y=\mathrm{sign}(x)$, and the neuron is $f(x)=a\tanh(pwx)/p$, with $f=awx$ at $p=0$. Both $a$ and $w$ follow gradient flow with the same learning rate $\eta$ on $\mathcal L=\mathbb E[(f-y)^2]/2$. At $p=0$ the network is linear and only the product $aw$ matters. The best linear fit is $aw=\mathbb E[xy]/\mathbb E[x^2]=\mathbb E|x|=\sqrt{2/\pi}$, with loss $(1-2/\pi)/2$. We start from this fit with $w=1$ and sweep $p$ from 0 to 1 and back at $|\dot p|=v$.
The curves of Fig.~\ref{fig:hidden_memory} of the main text come from integrating the gradient flow equations for both weights numerically, with $\eta=1$ and $v=10^{-4}$. 

\subsection{The nonlinearity depends only on $pw$}\label{sec:neuron_M}

Since $f$ is odd, $\mathbb E[f]=0$ and its affine projection is $\mathbb E[xf]\,x$. The prefactor $a/p$ then cancels from $M$, which depends only on the effective sharpness $\rho=pw$,
\begin{equation}
    \begin{gathered}
    M^2(\rho)=1-\frac{D(\rho)^2}{S(\rho)},\\
    D(\rho)=\mathbb E[x\tanh(\rho x)],\qquad S(\rho)=\mathbb E[\tanh^2(\rho x)].
    \end{gathered}
    \label{eq:neuron_M}
\end{equation}
At small $\rho$, $D^2/S\to1$, so we need to expand $\tanh$ to fifth order, which gives $M\approx\sqrt{2/3}\,\rho^2$. At fixed $w$, this is the $p^2$ background of Fig.~\figref{fig:onset}{c}. As $\rho\to\infty$, $\tanh(\rho x)\to\mathrm{sign}(x)$, and $M$ approaches the nonaffine fraction of the target, $\sqrt{1-2/\pi}\approx0.60$ [Fig.~\figref{fig:neuron_model}{b}].

To show that $M$ increases monotonically between these limits, we use an inequality that will also give the ordering of the branches. Let $U=|x|$ and $s(U)=\tanh(\rho U)$. The feature $s$ increases with $U$, whereas its relative growth with sharpness,
\begin{equation}
    d(U)=\frac{\partial_\rho s}{s}=\frac{2U}{\sinh(2\rho U)},
    \label{eq:neuron_d}
\end{equation}
decreases with $U$. In other words, the large inputs are already close to saturation, and sharpening the neuron mostly affects the small ones. For any weighted average over $U$, a function that increases with $U$ and one that decreases with it have a negative covariance. Writing $\langle F\rangle=\mathbb E[s^2F]/\mathbb E[s^2]$, and using $D=\mathbb E[Us]$ and $\partial_\rho s=sd$,
\begin{equation}
    \frac{d}{d\rho}\ln\frac{D}{\sqrt S}=\frac{\langle (U/s)\,d\rangle}{\langle U/s\rangle}-\langle d\rangle=\frac{\mathrm{Cov}(U/s,d)}{\langle U/s\rangle}<0,
\end{equation}
since $U/s$ increases with $U$. Thus $D^2/S$ decreases and $M$ increases with $\rho$. This is a property of the functions the neuron can represent, so $M$ stays below the nonaffine fraction of the target for any trajectory of the weights.

\subsection{Fast readout}\label{sec:neuron_reduction}

To see why the branches are ordered, we eliminate the readout. At fixed $p$ and $w$, the loss is quadratic in $a$,
\begin{equation}
    \begin{gathered}
    \mathcal L=\frac12\left(Qa^2-2Ca+1\right),\qquad Q=\mathbb E[\phi^2],\\
    C=\mathbb E[y\phi],\qquad \phi(x)=\frac{\tanh(pwx)}p.
    \end{gathered}
\end{equation}
The readout therefore relaxes toward $a_*=C/Q$ at the rate $\eta Q$. If this is much faster than the change of $w$, the readout stays at $a_*$, and $w$ moves on the reduced loss $\mathcal L_{\rm red}=\min_a\mathcal L=(1-C^2/Q)/2$. With $C=R/p$ and $Q=S/p^2$, where $R(\rho)=\mathbb E[\mathrm{sign}(x)\tanh(\rho x)]$, the factors of $p$ cancel,
\begin{equation}
    \mathcal L_{\rm red}(\rho)=\frac12\left[1-\frac{R(\rho)^2}{S(\rho)}\right].
    \label{eq:neuron_V}
\end{equation}
Since $\partial_a\mathcal L=0$ at $a_*$, the derivative of $\mathcal L_{\rm red}$ with respect to $w$ equals that of $\mathcal L$ at $a=a_*$. The reduced dynamics is therefore the original gradient flow of the hidden weight, evaluated at the optimal readout,
\begin{equation}
    \dot w=-\eta\,p\mathcal L_{\rm red}'(pw).
    \label{eq:neuron_flow}
\end{equation}

With equal learning rates, as in Fig.~\ref{fig:hidden_memory}, Eq.~\eqref{eq:neuron_flow} still follows the full dynamics closely. The difference is largest early in the upsweep [Fig.~\figref{fig:neuron_model}{c}]. There, the full dynamics must keep the linear fit $aw\approx\sqrt{2/\pi}$ while $w$ grows, so $a$ decreases by $\sqrt{2/\pi}\,dw/w^2$ for every increase $dw$. Gradient flow along this valley of the loss moves $a$ and $w$ together, which slows the growth of $w$ relative to Eq.~\eqref{eq:neuron_flow} by the factor $1/[1+2/(\pi w^4)]$. 

For the sign target, the reduced loss decreases as the neuron sharpens [Fig.~\figref{fig:neuron_model}{a}]. To make this precise, we note that $R=\mathbb E[s]$ and $S=\mathbb E[s^2]$, and use the average $\langle F\rangle_s=\mathbb E[sF]/\mathbb E[s]$,
\begin{equation}
    \frac{d}{d\rho}\ln\frac{R^2}{S}=2\langle d\rangle_s-2\frac{\langle sd\rangle_s}{\langle s\rangle_s}=-\frac{2\,\mathrm{Cov}_s(s,d)}{\langle s\rangle_s}>0.
\end{equation}
Hence $\mathcal L_{\rm red}'(\rho)<0$, and Eq.~\eqref{eq:neuron_flow} gives $\dot w>0$ whenever $p,w>0$. The hidden weight grows during \emph{both} sweeps, despite the reversal in $p$.
This is the \emph{memory} of the model. Consider two visits to the same $p$, at a time $t_\uparrow$ on the upsweep and a later time $t_\downarrow$ on the downsweep. Between them, training continues, first up to the turning point and then back down, without resetting the weights. Therefore
\begin{equation}
    w(t_\downarrow)-w(t_\uparrow)=\int_{t_\uparrow}^{t_\downarrow}\dot w\,dt>0.
    \label{eq:neuron_memory}
\end{equation}
At the same $p$, the downsweep has a larger $\rho=pw$, and since $M$ increases with $\rho$, a larger $M$. The argument holds for any sweep speed, turning point, or stepwise protocol, since it only requires $\dot w>0$ at every positive $p$.

\subsection{Growth of the hidden scale}\label{sec:neuron_growth}

While the neuron is nearly linear, the reduction gives the growth of the hidden weight in closed form. Expanding $\tanh$ to third order in Eq.~\eqref{eq:neuron_V},
\begin{equation}
    \mathcal L_{\rm red}(\rho)=\frac12\left(1-\frac2\pi\right)-\frac2{3\pi}\rho^2+O(\rho^4),
    \label{eq:neuron_small}
\end{equation}
so that Eq.~\eqref{eq:neuron_flow} becomes $\dot w\approx(4\eta/3\pi)\,p^2w$. Training therefore amplifies the hidden scale exponentially, at a rate set by $p^2$. Since the readout relaxes at the rate $\eta Q\approx\eta w^2$, this also shows that the fast-readout reduction is controlled when $p\ll w$. On an upsweep at speed $v$, integrating $dw/dp=\dot w/v$ gives
\begin{equation}
    w_\uparrow(p)\approx w_0\exp\left(\frac{4\eta p^3}{9\pi v}\right),
    \label{eq:neuron_growth}
\end{equation}
which follows the reduced dynamics until $\rho$ approaches one [Fig.~\figref{fig:neuron_model}{c}]. Combined with $M\approx\sqrt{2/3}\,(pw)^2$, this turns a small $p^2$ background into a rapid rise.

The rise occurs when $\rho=pw_\uparrow(p)$ becomes of order one, i.e., at $p_\uparrow^3\approx(9\pi v/4\eta)\ln[1/(p_\uparrow w_0)]$. The upsweep onset of this model therefore scales as $v^{1/3}$ up to a logarithm, and our numerics give an effective exponent of 0.30 for $v$ between $10^{-5}$ and $10^{-3}$. This is not the measured $T^{-1/5}$ of Fig.~\figref{fig:hysteresis}{c}, which the readout model reproduces. We also note that the loops at different sweep speeds do not collapse.

\bibliography{library}

\end{document}